\documentclass[twocolumn]{aastex702}
\usepackage{amsmath,amssymb,bm,graphicx}
\usepackage{needspace,placeins}
\renewcommand{\textcolor}[2]{#2}
\shorttitle{Relativistic Cassini Dynamics with a Fixed Axis}
\shortauthors{Wang, Sun, and Zhang}
\begin{document}
\title{Relativistic Spin--Orbit Dynamics of Highly Oblique Exoplanetary Systems I: Cassini Equilibria and Separatrix-Mediated Transitions with a Fixed External Axis}
\author[0000-0003-0506-054X]{Ying Wang}
\affiliation{School of Mathematics, Physics and Statistics, Shanghai
University of Engineering Science, 333 Longteng Road,\\
Shanghai 201620, China}
\email{wangying424524@163.com}

\author[0000-0003-2620-6835]{Wei Sun}
\affiliation{School of Mathematics, Physics and Statistics, Shanghai
University of Engineering Science, 333 Longteng Road,\\
Shanghai 201620, China}
\email{sunweiay@163.com}
\correspondingauthor{Wei Sun}

\author[0000-0003-3491-6394]{Hui Zhang}
\affiliation{Shanghai Astronomical Observatory, Chinese Academy of Sciences, \\
80 Nandan Road, Shanghai 200030, China}
\email{zhangh@shao.ac.cn}
\begin{abstract}
The large stellar obliquities observed in hot-Jupiter systems motivate studying how externally driven orbital precession alters stellar-spin dynamics. In the fixed-external-axis approximation, we use an orbit-averaged Hamiltonian with prescribed histories and no orbital back-reaction to examine leading-order post-Newtonian (PN) stellar-spin precession. Relativity shifts Cassini equilibria, the separatrix, and the center--saddle coalescence threshold; at $I=20^\circ$ and $\epsilon=0.048079$, the critical parameter shifts by $0.03372$. This changes the target island's parameter range but does not determine capture. We compare paired PN-off and PN-on calculations for controlled decreases in classical stellar-spin and external nodal precession, and for increased nodal precession. We distinguish first entry, continuous retention, recapture after exit, total final capture, and terminal libration about the target Cassini center. More entries need not yield more retained or terminally librating trajectories, and terminal libration does not establish a preceding capture. The relativistic change depends on $I$, $\epsilon$, the evolving coefficients, their order, and the evolution time; the duration scans do not establish a universal monotonic rate dependence. The energy margin relative to the instantaneous saddle explains post-entry retention and escape, and phase-resolved integrations confirm recapture. The reported fractions are conditional on the chosen phase ensemble and controlled histories and are not occurrence rates for self-consistent planetary systems. Relativistic Cassini dynamics must therefore be assessed from the static phase-space structure, actual separatrix crossings, and terminal motion together; neither a critical-parameter shift nor terminal libration alone determines capture.
\end{abstract}


\section{Introduction}\label{sec:intro}
Spin--orbit misalignments of hot and warm Jupiter hosts are among the few observables that directly probe the three-dimensional architecture of exoplanetary systems. Measurements from the Rossiter--McLaughlin effect, projected stellar rotation, and spot-crossing events show that short-period giant-planet systems range from nearly aligned to highly tilted and even retrograde configurations \citep{TriaudEtal2010,Schlaufman2010,AlbrechtEtal2012,WinnFabrycky2015,DawsonJohnson2018}. The true stellar obliquity is the angle between the stellar spin and planetary orbital angular momentum, not the tilt of either axis relative to an arbitrary reference plane. Because semimajor axes, eccentricities, and external angular-momentum reservoirs can continue to evolve after formation, the obliquity distribution is a useful diagnostic of hot-Jupiter formation and later dynamical histories. Inclination also affects the long-term stability of multiplanet systems; numerical studies show that mutual inclinations, planet masses, and orbital spacings jointly control instability timescales \citep{MurrayDermott1999,ZhouEtal2007,WangEtal2019}.

Existing explanations fall broadly into two classes. The first consists of post-disk dynamical channels, including planet--planet scattering, Kozai--Lidov oscillations followed by tidal circularization, and long-term chaotic evolution driven by companions or multiplanet interactions \citep{RasioFord1996,FabryckyTremaine2007,ChatterjeeEtal2008,NagasawaEtal2008,StorchEtal2014}. These mechanisms can generate large eccentricities and large obliquities, but they typically require strong scattering, a high-eccentricity phase, or sustained external perturbations. Systematic comparisons of high-eccentricity hot-Jupiter formation channels indicate that scattering, Kozai--Lidov migration, nearly coplanar high-eccentricity migration, and secular chaos are not equivalent routes, and that observed samples may contain both disk-migration-dominated and dynamically excited populations \citep{WinnFabrycky2015,DawsonJohnson2018,WangEtal2017}.

The second class consists of primordial or late-formation misalignment mechanisms. Turbulent accretion, magnetic star--disk interaction, companion-torqued protoplanetary disks, and secular disk precession driven by binaries or wide outer disks can all make the planet-forming disk noncoplanar with the stellar spin \citep{BateEtal2010,LaiEtal2011,FoucartLai2011,Batygin2012,SpaldingBatygin2015,ZanazziLai2018}. These mechanisms need not themselves deliver a planet to a close-in orbit, but they can provide a nonzero initial tilt for later spin--orbit evolution. Inclined outer disks and polar circumbinary disks also provide concrete external angular-momentum reservoirs; the polar circumbinary disk of 99 Herculis, for example, illustrates that nearly polar external structures can be dynamically stable while imposing constraints on planet formation and collisional growth \citep{FaragoLaskar2010,KennedyEtal2012,WangEtal2023}. Large stellar obliquities can therefore arise either from strong post-formation excitation or from a disk or external angular-momentum reservoir that was already tilted during formation.

In these settings, the orbit--spin angle is not specified by a single mechanism; it is controlled by stellar spin precession, planetary nodal precession, external angular momentum, and possible angular-momentum back-reaction. A close-in planet torques the host star's rotational quadrupole and makes the stellar spin precess about the planetary orbit normal, while a distant companion, wide disk, or residual disk can drive nodal precession of the inner orbit. The true obliquity therefore depends on the coupled precession of the spin and orbit normal, even for a nearly circular inner orbit \citep{BoueFabrycky2014,AndersonLai2018}. If the external nodal precession rate, the stellar spin precession rate, or their ratio changes slowly with time, the system can also cross a secular spin--orbit resonance and undergo Cassini-state capture or separatrix crossing.

In the limiting problem in which the orbit precesses uniformly about a fixed external axis and the stellar spin does not react back on the orbit, Cassini states are stationary spin orientations in the orbit-precessing frame. Colombo's top and its later analyses establish the equilibrium structure and phase-space dynamics of this problem \citep{Colombo1966,WardHamilton2004,HaponiakEtal2020}. In a planetary system, however, the spin and orbital angular momenta need not be negligible relative to the external angular momentum. The torques can then change both the stellar obliquity and the inclination between the inner orbital plane and the plane normal to the external angular momentum, so a prescribed orbit normal is no longer sufficient. This finite-angular-momentum problem has a substantial Newtonian literature. \citet{BoueFabrycky2014a} developed a vectorial secular representation, and \citet{BoueFabrycky2014} used it to classify stellar spin--orbit evolution under an inclined companion, including large obliquity oscillations near comparable spin and orbital precession rates. \citet{Correia2015} formulated Cassini equilibria for the nonrestricted quadrupolar problem without requiring a constant mutual inclination between the inner and outer orbital planes or a constant precession rate. We use this established vector formulation and add the leading relativistic spin-precession term to the classical interactions.

Time-dependent forcing can further change which equilibria and trajectories are accessible. \citet{AndersonLai2018} showed that stellar spin-down can move a planet--companion system through a secular spin--orbit resonance and reduce the mutual inclination between the inner planetary orbit and companion orbit as the obliquity grows. In a different setting, \citet{AndersonLai2021} modeled a stellar binary with a dispersing circumbinary disk and found that spin feedback alters the binary--disk inclination during obliquity excitation. \citet{SuLai2022} analyzed tidal dissipation and capture into planetary-spin Cassini states in a Colombo-top model. Together, these studies show that slowly varying precession and feedback can move a system through resonance. They also motivate a stricter definition of capture: a trajectory must cross the relevant separatrix, rather than merely remain bounded during a later diagnostic interval in a different Hamiltonian problem.

The leading post-Newtonian spin--orbit interaction also makes the stellar spin precess about the inner orbital angular momentum \citep{Kidder1995}. \citet{YuanEtal2025} examined relativistic spin evolution in inclined planetary configurations. The term considered here is an orientation torque on the spin, with a reciprocal orbital response when angular momentum is finite; it is distinct from the spin-independent 1PN precession of the orbital periapse. For an isolated circular spin--orbit pair, this precession alone preserves the true stellar obliquity. With an additional torque on the orbit, it can instead change the relative spin and orbital precession rates. \textcolor{blue}{In the full two-body dynamics, the Newtonian stellar-quadrupole and relativistic spin--orbit interactions are post-Keplerian (pK) perturbations. In our fixed-axis reduction, we retain their contributions to stellar-spin precession through $\alpha$ and $\nu$, while prescribing the orbital nodal rate $g(t)$ rather than solving its pK evolution.} \textcolor{blue}{Related studies have calculated obliquity variations for rogue planets near supermassive black holes \citep{Iorio2020ApJ89682}, planets around neutron stars \citep{Iorio2021AJ16251}, and exomoons \citep{Iorio2022AJ16355}. They quantify the amplitude and timescale of obliquity changes in their respective geometries and discuss possible implications for habitability. For a broad account of post-Newtonian orbital effects, see \citet{Iorio2024Book}.} \textcolor{blue}{Here we address a complementary dynamical question: how the leading relativistic spin term shifts fixed-axis Cassini equilibria and their separatrices, and how a moving separatrix changes entry, post-entry escape, and retention under prescribed coefficient histories.}

This paper focuses on the fixed-axis problem with negligible orbital back-reaction. We determine how the relativistic parameter and mutual inclination shift the center--saddle coalescence on a selected Cassini branch. We then follow matched PN-off and PN-on trajectories along prescribed coefficient histories to determine how entry, escape, recapture, and terminal motion depend on that history. Entry, post-entry escape, and final motion are assessed separately using uniform initial-phase ensembles and the energy difference from the instantaneous saddle. Finite-angular-momentum feedback is outside the present calculation; the coefficient histories are controlled inputs, not a self-consistent disk or stellar evolution model.

\section{Fixed-Axis Model and Numerical Criteria}\label{sec:model}\subsection{Geometry and Precession Frequencies}
\begin{figure*}[tp]
\centering\includegraphics[width=0.95\textwidth,height=.60\textheight,keepaspectratio]{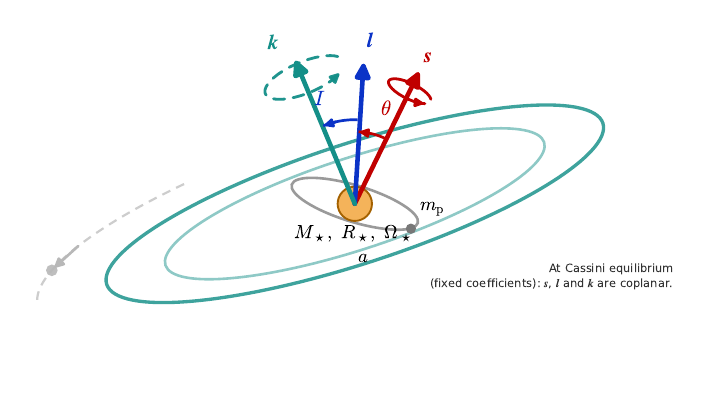}
\caption{Geometry of the fixed-axis model, shown with a residual disk and an inner planetary orbit. The vectors $\boldsymbol{k}$, $\boldsymbol{l}$, and $\boldsymbol{s}$ denote the fixed external axis, the inner-orbit normal, and the stellar spin direction, respectively. The labels $I$ and $\theta$ mark the orbit--external-axis and spin--orbit inclinations. The annotation in the lower right states the Cassini-equilibrium condition; all geometrical sizes are schematic.}\label{fig:model_geometry}
\end{figure*}

In a right-handed inertial frame, $\boldsymbol s$, $\boldsymbol l$, and $\boldsymbol k$ are unit directions of stellar spin, a circular inner orbit, and a prescribed external axis. The true obliquity is $\theta=\arccos(\boldsymbol s\cdot\boldsymbol l)$, and $I=\arccos(\boldsymbol l\cdot\boldsymbol k)$. Neglecting spin feedback on the orbit and orbital feedback on the external axis keeps $I$ constant. We prescribe $\dot{\boldsymbol l}=g(t)\boldsymbol k\times\boldsymbol l$, with $g<0$ for retrograde motion about $+\boldsymbol k$. The semimajor axis is fixed; eccentricity dynamics, planetary spin, tides, and migration are neglected. Figure~\ref{fig:model_geometry} shows the geometry and fixed-axis equilibrium.

For stellar mass $M_\star$, radius $R_\star$, angular spin rate $\Omega_\star$, planet mass $m_p$, inner-orbit semimajor axis $a$, and gravitational constant $G$, define
\begin{align}
&\makebox[0.45\textwidth][l]{$S=k_I M_\star R_\star^2\Omega_\star,$}\nonumber\\
&\makebox[0.45\textwidth][l]{$J_{2,\star}=k_q\dfrac{\Omega_\star^2R_\star^3}{GM_\star},$}\label{eq:structure}\\
&\makebox[0.45\textwidth][l]{$L=\mu\sqrt{G(M_\star+m_p)a},$}\label{eq:L}\\
&\makebox[0.45\textwidth][l]{$\mu=\dfrac{M_\star m_p}{M_\star+m_p}.$}\nonumber
\end{align}
Here $S$ is the magnitude of stellar spin angular momentum, $J_{2,\star}$ is the rotational-quadrupole coefficient, $L$ is the magnitude of inner-orbit angular momentum, and $\mu$ is the stellar--planetary reduced mass. Unless otherwise stated, dimensional quantities are evaluated in SI units. The dimensionless coefficients $k_I$ and $k_q$ set the stellar moment of inertia and rotational quadrupole. The classical spin-precession coefficient follows from the orbit-averaged torque of the stellar rotational quadrupole \citep[e.g.,][]{BoueFabrycky2014,AndersonLai2018}; the leading relativistic spin-precession frequency is
\begin{align}
 &\alpha=\frac{3k_q}{2k_I}\frac{m_p}{M_\star}
       \left(\frac{R_\star}{a}\right)^3\Omega_\star,\label{eq:alpha}\\
 &\nu=\frac{GL}{c^2a^3}\left(2+\frac{3m_p}{2M_\star}\right).\label{eq:nu}
\end{align}
Here $c$ is the speed of light. Equation~(\ref{eq:nu}) is the orbit-averaged, single-spin part of the leading spin--orbit interaction \citep{Kidder1995}. It is proportional to $c^{-2}$ and is designated 1.5PN under the usual compact-object spin counting. We retain this orientation torque, not a complete post-Newtonian binary Hamiltonian. It is distinct from spin-independent 1PN apsidal precession, which does not directly change the orbit normal in our circular approximation.

With the above cross-product convention, the spin equation is
\begin{equation}
 \dot{\boldsymbol s}=(\alpha\cos\theta-\nu)
                      \boldsymbol s\times\boldsymbol l.\label{eq:spin}
\end{equation}
The relativistic term enters with the opposite sign to the rotational-quadrupole term for $\cos\theta>0$. Reciprocal spin--orbit torques preserve $\boldsymbol s\cdot\boldsymbol l$ in the absence of an external orbital torque. Neither this conservation nor a change in spin orientation relative to a fixed plane establishes an increase in the true obliquity.

Choose a fixed positive reference frequency $\alpha_{\rm ref}>0$ and define
\begin{equation}u=\alpha_{\rm ref}t,\quad f_\alpha=\alpha/\alpha_{\rm ref},\quad\epsilon=\nu/\alpha_{\rm ref},\quad\zeta=g/\alpha_{\rm ref}.\label{eq:scales}\end{equation}
All four variables are dimensionless; $\alpha$, $\nu$, $g$, and $\alpha_{\rm ref}$ have dimensions of inverse time. Thus $\lambda=\zeta/f_\alpha=g/\alpha$ is the signed ratio of the external nodal rate to classical spin precession, not another external rate. Primes and dots denote $d/du$ and $d/dt$.

\subsection{The Orbit-Precessing Hamiltonian}
In the frame rotating with angular velocity $g\boldsymbol k$, the spin Hamiltonian acquires the frame term $-Sg\boldsymbol s\cdot\boldsymbol k$. Let $p=\cos\theta$. Taking the inner-orbit angular-momentum direction $\boldsymbol l$ as the polar axis, we use the projection of the fixed external axis $\boldsymbol k$ onto the inner orbital plane as the zero-azimuth direction. The phase angle $\phi$ is the right-handed oriented angle about $+\boldsymbol l$, measured from the projection of $\boldsymbol k$ to the projection of the spin axis $\boldsymbol s$. For $0<I<\pi$ and $|p|<1$, $(\phi,p)$ are normalized canonical coordinates:
\begin{equation}\widetilde{\mathcal H}=-\frac{f_\alpha}{2}p^2+\epsilon p-\zeta\left[p\cos I+\sqrt{1-p^2}\sin I\cos\phi\right].\label{eq:fixedgeneral}\end{equation}
$\widetilde{\mathcal H}=H_{\rm rot}^{(s)}/(S\alpha_{\rm ref})$ and Hamilton's equations are $\phi'=\partial_p\widetilde{\mathcal H}$ and $p'=-\partial_\phi\widetilde{\mathcal H}$. The azimuth is undefined at $p=\pm1$, although vector motion can remain smooth. Appendix~\ref{app:torque_derivation} gives the frame transformation and precession terms.

\subsection{Prescribed Coefficient Histories and Representative Numerical Setup}

To examine spin evolution as the external forcing weakens, we prescribe the time dependence of the dimensionless coefficient $\zeta$ that controls the external orbital torque:
\begin{equation}
 \zeta(u)=\zeta_\infty+(\zeta_0-\zeta_\infty)
                  \exp[-\min(u,u_s)/\tau].\label{eq:history}
\end{equation}
$\zeta_0$, $\zeta_\infty$, and $\tau$ are the initial value, the asymptotic value if the evolution were continued, and the change timescale measured in dimensionless time $u$. The change stops at $u_s$; we define the actual endpoint $\zeta_{\rm end}\equiv\zeta(u_s)$ and hold $\zeta_{\rm end}$ thereafter. For finite $u_s$, $\zeta_{\rm end}$ generally differs from the asymptote $\zeta_\infty$. For the controlled examples in Sections~\ref{sec:spindownfixed} and~\ref{sec:capturefixed}, we also define a common ratio profile:
\begin{equation}
\begin{aligned}
h(w)&=3w^2-2w^3,\\
\lambda_{\rm path}(u;u_r)&=-0.03-0.32h(w),\\
w&=\min(u/u_r,1),\quad u\geq0.
\end{aligned}\label{eq:ratiohistory}
\end{equation}
Here $h$ is a dimensionless smooth interpolation function, distinct from the stellar spin-angular-momentum magnitude $S$; $u_r>0$ is the total change duration measured in $u$, and $\lambda_{\rm path}$ denotes a prescribed rate-ratio path. The endpoints $-0.03$ and $-0.35$ are chosen to probe the associated separatrix changes in this controlled experiment; $-0.32$ is their difference. The cubic satisfies $h(0)=0$, $h(1)=1$, and zero endpoint slopes, joining the beginning and end of the prescribed change smoothly. Neither these values nor this polynomial follow from a disk or stellar-evolution equation. Other histories are defined in their respective experiments. PN-off sets $\epsilon=0$; the representative PN-on calculations use $\epsilon_{\rm rep}\equiv0.0480789453$.
For each paired calculation, PN-off and PN-on use the same initial orbital normal, external axis, and stellar spin direction, specified by the same $\theta_0$ and $\phi_0$; they differ only in the relativistic parameter $\epsilon$. DOP853 integrations are checked against independent vector calculations for crossings and final motion; see Appendix~\ref{app:numerics}.
\subsection{Criteria for Region Entry, Retention, and Final Motion}\label{sec:classification}
Each instantaneous portrait uses the coefficient values at the selected time. Pair creation or coalescence of an elliptic center and a hyperbolic saddle is a center--saddle bifurcation. In the verified three-component topology, $\mathcal R_0$ is the above-saddle libration island containing the target $\phi=0$ Cassini center; $\mathcal R_+$ and $\mathcal R_-$ are the two lower-energy components containing smaller- and larger-obliquity centers. Their colors are pale blue, green, and purple. Region labels apply only while this partition exists. They identify neither an equilibrium nor, by themselves, libration about a center. Equilibria continued as parameters vary form equilibrium branches; at fixed parameters, a trajectory librates about an elliptic Cassini center on such a branch, not about the whole branch.

Let $N$ be the number of phases in the full initial ensemble for a given experiment. Count a trajectory in $N_{\rm enter}$ only if it starts outside the target island $\mathcal R_0$ and crosses inward while its separatrix exists; define $P_{\rm enter}=N_{\rm enter}/N$, counting each trajectory once regardless of how many entries occur. Initial occupancy or the appearance of an island around a trajectory is not capture. Of the first entrants, count in $N_{\rm sep}$ those that never leave and whose separatrix survives to the specified terminal diagnostic endpoint. Count in $N_{\rm post}$ those that never leave before boundary loss and then continue to librate about the same Cassini center through the terminal diagnostic. These classes are disjoint: $P_{\rm sep}=N_{\rm sep}/N$, $P_{\rm post}=N_{\rm post}/N$, and $P_{\rm keep}=P_{\rm sep}+P_{\rm post}\leq P_{\rm enter}$. Here $P_{\rm keep}$ denotes continuous retention from the first entry. If a trajectory enters, exits, and subsequently crosses inward again while the separatrix still exists, the later event is a recapture. It is retained after recapture only if it does not leave after the last entry and is finally confirmed to librate about the same Cassini center. These fractions use the full initial ensemble, with each experiment's diagnostic endpoint specified in its results section. Section~\ref{sec:commonhistorymap} separately defines conditional capture fractions on the common initially external phases. Departure from $\mathcal R_0$ is target-island escape. A trajectory initially inside $\mathcal R_0$ that leaves and later reenters is classified as a return, not as capture from an initially external state.

Final motion is classified using complete return cycles, a valid phase coordinate, final energy contours, and continuous tracking of equilibria. Final libration without verified entry does not establish retained capture, and separatrix loss alone does not determine final motion. Inadequate diagnostics, coordinate singularities, and unavailable region topology are recorded separately.

To distinguish a terminal state, continuous retention after first entry, and recapture after escape, let $b$ label the tracked Cassini center and continue to use all $N$ initial phases as the denominator:
\begin{equation}
 \begin{aligned}
 P_{\rm final\,lib}^{(b)}&=\frac{1}{N}\sum_{j=1}^{N}\mathcal I_{{\rm lib},j}^{(b)},\\
 P_{\rm cont,final}^{(b)}&=\frac{1}{N}\sum_{j=1}^{N}
 \mathcal I_{{\rm cont},j}^{(b)}\mathcal I_{{\rm lib},j}^{(b)},\\
 P_{\rm recap,final}^{(b)}&=\frac{1}{N}\sum_{j=1}^{N}
 \mathcal I_{{\rm recap},j}^{(b)}\mathcal I_{{\rm lib},j}^{(b)},\\
 P_{\rm cap,final}^{(b)}&=P_{\rm cont,final}^{(b)}+P_{\rm recap,final}^{(b)}.
 \end{aligned}
 \label{eq:finalcapturefractions}
\end{equation}
Here, $\mathcal I_{{\rm lib},j}^{(b)}=1$ means that trajectory $j$ is confirmed to librate about Cassini center $b$ during the terminal diagnostic after the coefficients stop changing; it does not require a prior capture. The indicator $\mathcal I_{{\rm cont},j}^{(b)}=1$ requires an initially external trajectory to enter while the separatrix exists and never leave after its first entry. The indicator $\mathcal I_{{\rm recap},j}^{(b)}=1$ requires at least one exit after entry, a later inward crossing while the separatrix still exists, and no exit after the last entry. If the separatrix disappears after the final entry, both classes must additionally satisfy the $P_{\rm post}$ criterion of continued libration about the same center. The final-capture fraction $P_{\rm cap,final}^{(b)}$ counts trajectories and is the sum of the mutually exclusive continuous-retention and recapture classes. The terminal-libration fraction $P_{\rm final\,lib}^{(b)}$ may also include initial occupants or trajectories enclosed when the island forms, and therefore need not equal the final-capture fraction.

These criteria separate the instantaneous phase-space structure, separatrix-crossing history, and terminal dynamical state. We now use them to determine how the relativistic term modifies the Cassini equilibria and separatrices of the fixed-axis model, and then compare entry, escape, continuous retention, recapture, and final motion under different prescribed coefficient histories.

\Needspace{12\baselineskip}
\section{Phase-Space Structure and Separatrix Crossings in the Fixed-Axis Model}\label{sec:fixed}
We begin with the fixed-parameter phase-space structure and then follow trajectories while the coefficients vary. The first calculation locates the relativistic shift of the Cassini equilibria and the center--saddle threshold; the subsequent calculations test how trajectories cross and leave the moving separatrix. Static bifurcation, separatrix entry, post-entry retention, and final Cassini libration are diagnosed separately rather than inferring capture directly from changes in equilibrium structure.

\subsection{Relativistic Corrections to the Fixed-Axis Hamiltonian Parameters}
We begin by computing the fixed-axis Cassini equilibria at fixed parameter values. For this calculation we set $f_\alpha=1$ and hold $\epsilon$, $\zeta$, and $I$ fixed. The rotating-frame Hamiltonian from Section~\ref{sec:model} then takes the two-parameter form
\begin{align}
 \widetilde{\mathcal H}
 &=-\frac{p^2}{2}+\epsilon p
 -\zeta\left[p\cos I+\sqrt{1-p^2}\sin I\cos\phi\right]\nonumber\\
 &=-\frac{p^2}{2}+Bp+C\sqrt{1-p^2}\cos\phi,\label{eq:fixedH}\\
 B&=\epsilon-\zeta\cos I,\qquad C=-\zeta\sin I.\label{eq:BC}
\end{align}
Equation~(\ref{eq:fixedH}) is the established two-parameter Colombo top \citep{HaponiakEtal2020}. At fixed $I$ and $\zeta$, adding $\epsilon$ changes $B$ by $\epsilon$ but leaves $C$ unchanged; it moves the system through this Hamiltonian family rather than changing the family's functional form. Nondegenerate center--saddle bifurcations lie on the smooth parts of the critical curve $|B|^{2/3}+|C|^{2/3}=1$ and must also satisfy the root-coalescence conditions along the chosen parameter path (Appendix~\ref{app:fixed_stability}). Figure~\ref{fig:fixed} shows the two parameter paths and their intersections with that curve.

\subsection{Relativistic Shift of the Center--Saddle Coalescence Threshold}
We examine equilibria of equation~(\ref{eq:fixedH}) at specified instantaneous parameters, not trajectories evolving while those parameters vary. As in the preceding subsection, we set $f_\alpha=1$ and hold $\epsilon$, $\zeta$, and $I$ fixed when locating each equilibrium. For $|p|<1$ and $C\ne0$, Hamilton's equations, $\phi'=\partial_p\widetilde{\mathcal H}$ and $p'=-\partial_\phi\widetilde{\mathcal H}$, place the equilibria on the coplanar branches $\phi=0$ and $\pi$. The mixed second partial derivative $\widetilde{\mathcal H}_{p\phi}$ is proportional to $\sin\phi$ and therefore vanishes on both branches. The linearized equations give an elliptic center when $\widetilde{\mathcal H}_{pp}\widetilde{\mathcal H}_{\phi\phi}>0$ and a hyperbolic saddle when this product is negative. A zero product gives zero eigenvalues; this alone does not establish a nondegenerate center--saddle bifurcation. Appendix~\ref{app:fixed_stability} gives the derivation.

\begin{figure*}[tp]
\centering\includegraphics[width=0.96\textwidth,height=.60\textheight,keepaspectratio]{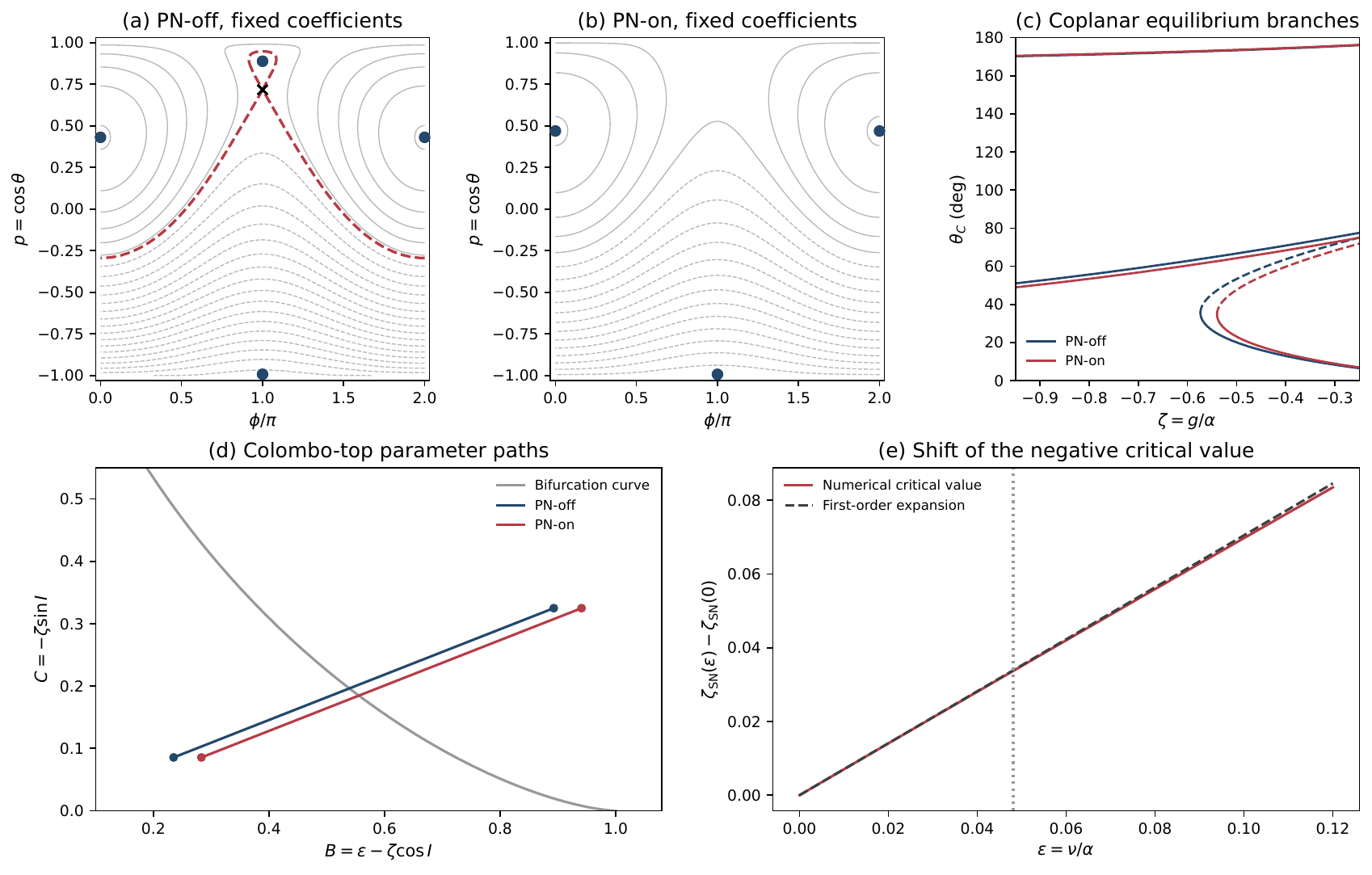}
\caption{Fixed-axis dynamics at $I=20^\circ$. (a,b) Contours of equation~(\ref{eq:fixedH}) at $\zeta=-0.555$, with $\epsilon=0$ and $\epsilon=\epsilon_{\rm rep}$ as adopted here, respectively. Black dots mark elliptic Cassini equilibria (centers), the black cross marks a hyperbolic Cassini equilibrium (saddle), and the red contour is its separatrix. The endpoints $\phi/\pi=0$ and $2$ are the same periodic boundary, so repeated endpoint dots denote the same $\phi=0$ equilibrium; the axis limits are extended slightly to display markers near $p=\pm1$ and the phase boundary. (c) PN-off (blue) and PN-on (red) equilibrium branches; solid and dashed curves denote elliptic centers and hyperbolic saddles. (d) Parameter paths for $\zeta=-0.95$ to $-0.25$, with the Colombo-top center--saddle bifurcation curve in gray and dots at path endpoints. (e) Directly calculated shift of the center--saddle bifurcation with $\zeta_{\rm SN}<0$ and the first-order expansion in equation~(\ref{eq:foldslope}); the vertical dotted line marks this value of $\epsilon$. The panels describe equilibrium structure and its displacement, without assigning capture probabilities.}\label{fig:fixed}
\end{figure*}

\begin{figure*}[tp]
\centering\includegraphics[width=0.76\textwidth]{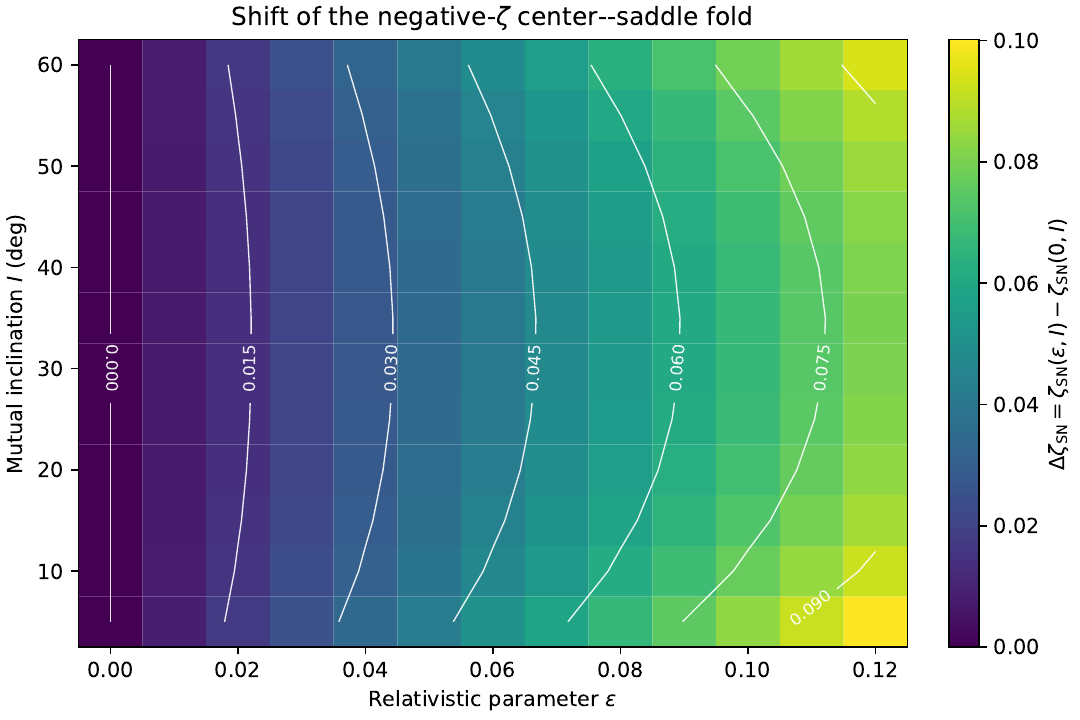}
\caption{Relativistic displacement of the center--saddle coalescence on the selected $\phi=\pi$, $\zeta_{\rm SN}<0$ Cassini branch for $f_\alpha=1$. The color and contours show $\Delta\zeta_{\rm SN}=\zeta_{\rm SN}(\epsilon,I)-\zeta_{\rm SN}(0,I)$, obtained from $F=F_\theta=0$ with the nondegeneracy conditions stated in the text. The grid has $\Delta\epsilon=0.01$ and $\Delta I=5^\circ$ over $0\leq\epsilon\leq0.12$ and $5^\circ\leq I\leq60^\circ$; all grid points contain the tracked fold. Both $\epsilon$ and $\zeta$ are dimensionless. This fixed-parameter equilibrium map does not give a capture fraction.}\label{fig:foldmap}
\end{figure*}

On the $\phi=\pi$ coplanar branch, the spin--orbit angle $\theta$ of each Cassini equilibrium satisfies
\begin{equation}
 F(\theta;\zeta,\epsilon,I)=(\cos\theta-\epsilon)\sin\theta+
                         \zeta\sin(\theta+I)=0.\label{eq:Ffixed}
\end{equation}
The two roots corresponding to Cassini equilibria on this branch coalesce where $F_\theta=0$ as well as $F=0$. With $\zeta$ as the control parameter, a nondegenerate center--saddle bifurcation also requires $F_{\theta\theta}\ne0$, $F_\zeta\ne0$, and nonzero phase-direction curvature, $\widetilde{\mathcal H}_{\phi\phi}\ne0$; see Appendix~\ref{app:fixed_stability}. We now hold $I$ and $f_\alpha=1$ fixed, vary $\epsilon$ as a parameter, and follow the same locus of center--saddle coalescence points while these conditions continue to hold, writing its location as $\theta_{\rm SN}(\epsilon)$ and $\zeta_{\rm SN}(\epsilon)$. Taking the total derivative of $F=0$ along this branch, the term containing $d\theta_{\rm SN}/d\epsilon$ vanishes because $F_\theta=0$ at every center--saddle bifurcation. Since $F_\epsilon=-\sin\theta$ and $F_\zeta=\sin(\theta+I)$, we obtain
\begin{equation}
 \frac{d\zeta_{\rm SN}}{d\epsilon}
 =\frac{\sin\theta_{\rm SN}}{\sin(\theta_{\rm SN}+I)}.\label{eq:foldslope}
\end{equation}
This is the local response of the critical $\zeta$ along the selected coalescence locus. It requires $\sin(\theta_{\rm SN}+I)\ne0$, while $F_{\theta\theta}$ and $\widetilde{\mathcal H}_{\phi\phi}$ remain nonzero along the branch. Below we consider the retrograde nodal-precession branch, for which $\zeta_{\rm SN}<0$ under our sign convention. At $\epsilon=0$ and $0<I<\pi/2$,
\begin{align}
 &\tan\theta_{\rm SN,0}=(\tan I)^{1/3},\nonumber\\
 &\zeta_{\rm SN,0}=-\left[(\sin I)^{2/3}+
                                (\cos I)^{2/3}\right]^{-3/2}.\label{eq:classicalfold}
\end{align}
The first-order correction is equation~(\ref{eq:foldslope}) evaluated at $\theta_{\rm SN,0}$, multiplied by $\epsilon$, with an $O(\epsilon^2)$ remainder. For $I=20^\circ$ the slope is $0.70486$. Direct root finding gives $\zeta_{\rm SN}=-0.57365$ without PN and $\zeta_{\rm SN}=-0.53993$ for $\epsilon=\epsilon_{\rm rep}$ as adopted here, a shift of $0.03372$. The first-order estimate is $0.03389$. These values are compared in Figure~\ref{fig:fixed}(e); Figure~\ref{fig:foldmap} maps the corresponding threshold displacement over a broader $(\epsilon,I)$ domain.

The calculation locates the bifurcation on the selected Cassini branch. It does not give a capture fraction, because capture also requires tracking individual trajectories as they encounter the moving separatrix and testing whether they remain inside. A shift in the critical value likewise does not imply that the island area grows along every parameter path or that every trajectory ends at a larger spin--orbit angle. As the center--saddle bifurcation is approached, the small-amplitude libration frequency near the center tends to zero. Comparing the exponential timescale in equation~(\ref{eq:history}) with a typical precession period away from the center--saddle bifurcation therefore neither establishes the adiabatic approximation near the crossing nor shows that a trajectory has been captured.

The phase portraits in Figure~\ref{fig:fixed}(a,b) make the displacement explicit. At the same fixed $\zeta=-0.555$, the PN-off portrait contains a center--saddle pair and its separatrix, whereas the corresponding local island is absent in the PN-on portrait. Figure~\ref{fig:fixed}(c) places this difference on the equilibrium branches: the two portraits lie on different sides of their respective center--saddle bifurcations with $\zeta_{\rm SN}<0$. These are instantaneous phase portraits of equation~(\ref{eq:fixedH}), not trajectories generated while the parameter changes with time. They show how PN changes the phase-space structure encountered along the same parameter path; a capture claim additionally requires a trajectory analysis.

The fold map in Figure~\ref{fig:foldmap} extends the $I=20^\circ$ example across a modest two-parameter domain. Along the tracked critical curve with $\zeta_{\rm SN}<0$, the shift is nonnegative and grows with $\epsilon$ over the sampled grid; its magnitude also depends on $I$. All sampled points retain the same nondegenerate center--saddle fold, so no interpolation across missing branches is used. The finite grid supports this statement only over the displayed interval; it does not establish behavior outside it. At the selected parameter point, the direct shift agrees with the previously quoted value $0.03372$.

\Needspace{5\baselineskip}
\subsection{Region Entry, Retention, and Final Motion during Stellar Spin-Down}\label{sec:spindownfixed}
Spin-down of the host star reduces its classical spin-precession rate and changes the relative precession of the spin and orbit, allowing the system to pass through a Cassini resonance \citep{AndersonLai2018}. We compare PN-off and PN-on trajectories with the same initial directions and prescribed parameter evolution to determine how relativistic spin precession affects separatrix crossing and whether the resonant region persists afterward. In the fixed-axis model, we keep the external nodal rate $g=\alpha_{\rm ref}\zeta$ fixed at $\zeta=-0.03$ and decrease the classical spin-precession coefficient using the ratio profile in equation~(\ref{eq:ratiohistory}):
\begin{equation}
\zeta(u)=-0.03,\qquad f_\alpha(u)=\frac{-0.03}{\lambda_{\rm path}(u;600)}.
\label{eq:spindownhistory}
\end{equation}
The ratio $\lambda=g/\alpha=\lambda_{\rm path}(u;600)$ runs from $-0.03$ to $-0.35$, so $|g|/\alpha$ rises from $0.03$ to $0.35$. This changes $\alpha$, not $g$; $f_\alpha$ falls from $1$ to $3/35\simeq0.0857$. We keep the relativistic precession frequency $\nu$ fixed in the PN-on calculation, so its contribution relative to classical spin precession increases; the PN-off calculation sets $\nu=0$. This prescription varies a precession coefficient without self-consistently calculating stellar structural evolution, spin-angular-momentum loss, or magnetic braking.

In the PN-off limit, our Hamiltonian reduces to the fixed-axis Cassini problem treated by \citet{AndersonLai2018} in the limit where spin angular momentum is much smaller than orbital angular momentum, written $S\ll L$ in our notation. Its control parameter is $\eta=|g|/\alpha=|\zeta|/f_\alpha$. Equation~(\ref{eq:classicalfold}) gives the classical center--saddle threshold $\eta_{\rm crit}=0.57365$ at $I=20^\circ$. The present path reaches only $\eta=0.35$ and therefore does not cross that classical threshold. With the relativistic term included, however, $\epsilon/f_\alpha$ also grows as $f_\alpha$ decreases, so the system follows a path in the two-parameter combination $(\eta,\epsilon/f_\alpha)$ and its topology can no longer be inferred from $\eta_{\rm crit}$ alone.

\begin{figure*}[tp]
\centering\includegraphics[width=0.91\textwidth,height=.60\textheight,keepaspectratio]{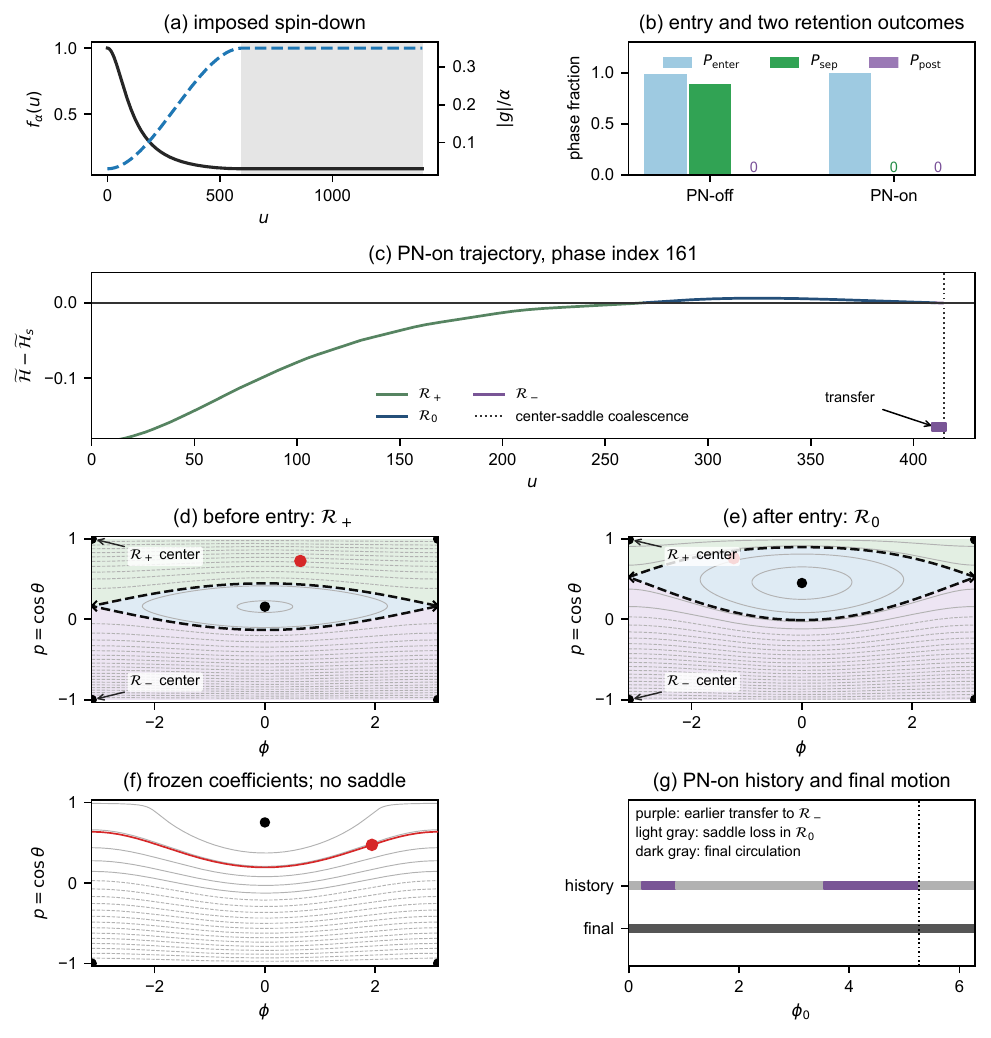}
\caption{Fixed-axis entry history and final motion during a prescribed decrease of the host star's classical spin-precession coefficient, with fixed external nodal rate $g$. (a) Coefficient evolution. (b) Entry fraction $P_{\rm enter}$ (blue), continuous retention within a surviving separatrix $P_{\rm sep}$ (green), and continued libration about the same Cassini center after separatrix loss $P_{\rm post}$ (purple hatching). Here the bar colors encode statistics rather than phase-space regions. Zero counts are explicitly marked; the two retention categories are not combined into one bar. (c) PN-on representative trajectory's energy relative to the saddle; blue, green, and purple denote $\mathcal R_0,\mathcal R_+,\mathcal R_-$. The dotted line marks the center--saddle bifurcation at $u\simeq414.67$. (d,e) Instantaneous portraits at $u=120$ and $300$; the black dashed contour is the saddle separatrix, black dots mark elliptic Cassini equilibria (centers), and the red dot is the actual trajectory state. Arrows identify the $\mathcal R_+$ and $\mathcal R_-$ centers near the upper and lower boundaries. (f) Final-coefficient portrait: no saddle or three-region partition remains. The red curve shows the trajectory over $600\leq u\leq1000$, and the dot marks $u=600$. The endpoints $\phi=-\pi$ and $\pi$ are the same periodic boundary, and identical endpoint markers denote the same equilibrium. The original target center survives, but this trajectory circulates. (g) Separate history and final-motion rows: $72$ phases transfer to $\mathcal R_-$ before saddle loss (purple), whereas $120$ remain in $\mathcal R_0$ until saddle loss (light gray); all $192$ ultimately circulate (dark gray). Final motion is checked through $u=7000$, without changing the coefficient evolution. The representative phase has zero-based index $161$, $\phi_0=161(2\pi/192)$.}\label{fig:spindownfixed}
\end{figure*}

Figure~\ref{fig:spindownfixed} compares the results for $I=20^\circ$, $\theta_0=45^\circ$, and $192$ uniformly spaced initial phases. The target $\mathcal R_0$ is the connected region containing the elliptic center at $\phi=0$. The saddle lies at $\phi=\pi$; denote its energy by $\widetilde{\mathcal H}_{\rm s}$ and its $p$ coordinate by $p_{\rm s}$. While the saddle exists, $\widetilde{\mathcal H}>\widetilde{\mathcal H}_{\rm s}$ identifies $\mathcal R_0$. The lower-energy side has two distinct components, $\mathcal R_+$ at $p>p_{\rm s}$ and $\mathcal R_-$ at $p<p_{\rm s}$, containing different $\phi=\pi$ equilibria. The sign of the energy difference alone therefore cannot distinguish those components.

We apply the entry and retention definitions in Section~\ref{sec:classification} to the region containing the original $\phi=0$ Cassini center. The histories below distinguish retention within its surviving separatrix, $P_{\rm sep}$, from continuous libration about the same Cassini center after boundary loss, $P_{\rm post}$. Final motion is diagnosed independently; neither persistence of the center nor boundary loss alone determines the result.

At fixed final coefficients, we distinguish motion close to a Cassini equilibrium within stated numerical thresholds, finite-amplitude libration about the target Cassini center, libration about another Cassini center, phase circulation, and unresolved motion. The center being orbited is identified by continuously tracking equilibria as parameters change, rather than by the proximity of final obliquity to a center. Complete-orbit phase winding and vector trajectories distinguish libration from circulation; a bounded phase over a short interval is insufficient. These final-motion classes are independent of the entry history. 

In the PN-off calculation, $189/192$ trajectories enter the target region and $170/192$ remain there through $u=1400$, giving $P_{\rm enter}=0.98438$ and $P_{\rm sep}=0.88542$; the other $19$ entrants subsequently move into the lower component. All $192$ PN-on trajectories enter the target region, but $72$ move into the lower component before the saddle disappears, and the other $120$ remain in the target region until that event at $u\simeq414.67$. The disappearing equilibria are the saddle and the smaller-obliquity $\phi=\pi$ center, not the target $\phi=0$ center. The target center survives, reaching $\theta\simeq41.16^\circ$ at the final coefficients. Its survival does not by itself establish continued libration of any trajectory. The initial $800$-unit final-state diagnostic interval was too short for every trajectory to complete the three return cycles required for classification. After extending the integrations to $u=7000$, all $170$ PN-off trajectories retained in the target region are confirmed to librate about the target Cassini center, whereas all $192$ PN-on trajectories circulate. No PN-on trajectory therefore satisfies continued libration about the same Cassini center after separatrix loss, so $P_{\rm post}=P_{\rm keep}=0$. This conclusion follows from the extended motion, not from separatrix disappearance alone. Table~\ref{tab:spindownoutcomes} separates the two retention categories from final motion; Appendix~\ref{app:numerics} gives the compressed numerical checks. These results are conditional on the specified parameter evolution and initial phases.

The PN-off result is consistent with the classical fixed-axis phase portrait of Anderson and Lai: this path does not reach the classical merger threshold, and the target separatrix remains present. The relativistic term instead causes the target-region separatrix to disappear earlier, at $u\simeq414.67$; for the phase ensemble used here, all PN-on trajectories subsequently circulate. This is qualitatively related to the transition to circulation following separatrix crossing in the classical study, but it is not a quantitative reproduction of its magnetic-braking evolution. In particular, the full model of \citet{AndersonLai2018} includes spin back-reaction on the orbit and can reduce the mutual inclination between the inner and outer orbits, whereas our fixed-$I$ model cannot test that orbital-feedback result.

These results show that, as the stellar classical spin precession weakens, relativistic precession can affect whether a trajectory enters the target libration region, whether it remains there after entry, and how it moves after the prescribed evolution ends. The relativistic term also changes when the target Cassini center merges with the adjacent saddle, allowing some trajectories that have already entered the libration region to leave it later. Entry into the target region therefore does not by itself imply final Cassini libration.

This experiment varies only the stellar classical spin-precession coefficient $f_\alpha$, while the external nodal-precession parameter $\zeta$ remains fixed. Along this path, both external and relativistic precession become stronger relative to classical spin precession. To determine whether the resulting PN differences depend on how the coefficients change, the next subsection instead holds the stellar spin-precession coefficient fixed and weakens only the external nodal precession.

\begin{table*}[t]\centering\small
\caption{Entry history and final motion in the fixed-axis model during a prescribed decrease of the stellar spin-precession coefficient at fixed external nodal rate}\label{tab:spindownoutcomes}
\begin{tabular}{lcc}
\hline\hline
Diagnostic & PN-off & PN-on\\
\hline
\multicolumn{3}{l}{\textit{Entry and departure history}}\\
Entered the original target region from outside & 189 & 192\\
Left the target before separatrix loss & 19 & 72\\
Remained in target until separatrix loss & 0 & 120\\
No entry detected & 3 & 0\\
\hline
\multicolumn{3}{l}{\textit{Retention following capture}}\\
After capture: stayed inside a surviving separatrix, $P_{\rm sep}$ & 170 & 0\\
\shortstack[l]{After capture: same-center libration\\after separatrix loss, $P_{\rm post}$} & 0 & 0\\
Combined retention, $P_{\rm keep}$ & 170 & 0\\
\hline
\multicolumn{3}{l}{\textit{Final motion}}\\
Close to a Cassini equilibrium within stated thresholds & 0 & 0\\
Libration about the target Cassini center & 170 & 0\\
Libration about another Cassini center & 0 & 0\\
Phase circulation & 22 & 192\\
Unresolved & 0 & 0\\
\hline
\multicolumn{3}{l}{\textit{Subdivision of libration about the target center}}\\
Region still bounded by a separatrix & 170 & 0\\
Libration persists after separatrix loss & 0 & 0\\
\hline
\end{tabular}
\par\smallskip\begin{minipage}{0.95\textwidth}\footnotesize This table reports the stellar spin-down experiment with $I=20^\circ$, $\theta_0=45^\circ$, and fixed external nodal rate $\zeta=-0.03$. The coefficient $f_\alpha(u)$ follows equation~(\ref{eq:spindownhistory}) and is held fixed after $u=600$. Each column counts 192 uniformly spaced initial phases; PN-off uses $\epsilon=0$ and PN-on uses $\epsilon=\epsilon_{\rm rep}$. History rows may overlap; final-motion categories are mutually exclusive. The classification criteria are given in Section~\ref{sec:classification}; final motion is checked through $u=7000$.\end{minipage}\end{table*}

\Needspace{5\baselineskip}
\subsection{Relativistic Changes in Final Cassini Libration during Weakening Nodal Precession}\label{sec:decliningcapturefixed}\label{sec:decliningmap}\label{sec:decliningpaths}
As the orbital torque exerted by an external companion or residual disk weakens, the nodal precession of the planetary orbit about the external axis also slows. For a disk-driven torque, this controlled history may serve as a simplified representation of the declining external precession associated with decreasing disk mass, but the prescribed coefficients are not a self-consistent disk-dispersal model. We use this history to ask whether relativistic precession changes the fraction of trajectories that leave the target libration region and the fraction that remain in libration about the target Cassini center after the coefficient evolution ends.

Although the two experiments change related precession ratios, they vary different physical coefficients. In the preceding subsection we reduced the stellar classical spin-precession coefficient, so both external and relativistic precession became stronger relative to classical spin precession. Here we keep $f_\alpha=1$ and reduce only the magnitude of the external nodal-precession rate. External precession therefore weakens relative to stellar spin precession, while the relativistic strength in the PN-on model remains fixed. In dimensionless form, $|\zeta|/f_\alpha$ decreases whereas $\epsilon/f_\alpha$ remains constant. These histories trace different paths through parameter space and cannot be treated as time reversals of one another.

We continue to use the Cassini center at phase $\phi=0$ as the target. To determine whether a trajectory lies inside or outside its libration island, we compare the instantaneous Hamiltonian of the trajectory with that of the adjacent saddle. While that saddle exists, define
\begin{equation}
\Delta_{\rm sep}=\widetilde{\mathcal H}-\widetilde{\mathcal H}_{\rm s}.\label{eq:declininggap}
\end{equation}
Here $\widetilde{\mathcal H}$ is the trajectory's Hamiltonian at the current time, and $\widetilde{\mathcal H}_{\rm s}$ is the Hamiltonian of the adjacent saddle at the same instantaneous parameter values. We use this difference to partition phase space only while the saddle and its separatrix exist. The connected region $\mathcal R_0$ with $\Delta_{\rm sep}>0$ contains the target center and is its libration island. The two components with $\Delta_{\rm sep}<0$ are labeled $\mathcal R_+$ and $\mathcal R_-$ according to $p>p_{\rm s}$ and $p<p_{\rm s}$. A transition from $\mathcal R_0$ to $\mathcal R_+$ is departure from the target island. The reverse transition is a return or entry, but it qualifies as Cassini capture only when the trajectory starts outside the island and satisfies the complete entry and final-state criteria in Section~\ref{sec:classification}. Region membership alone does not classify libration about another center. Initial occupation, or occupation when the island first appears, does not count as capture. No target-island captures satisfying this definition are detected in this experiment.

For the first example, we take $f_\alpha=1$, $I=20^\circ$, and $\theta_0=45^\circ$, and prescribe Equation~(\ref{eq:history}) with $(\zeta_0,\zeta_\infty)=(-0.95,-0.25)$, $\tau=40$, and $u_s=520$. The actual endpoint $\zeta_{\rm end}\equiv\zeta(u_s)=-0.25000158$ is subsequently held fixed. PN-off/on use $\epsilon=0$ and $\epsilon_{\rm rep}$. Table~\ref{tab:decliningoutcomes} compares departure histories and final states diagnosed through $u=2520$ for $192$ uniformly spaced phases: PN-on has fewer departures and more final librators about the target Cassini center. This is a comparison of escape and terminal occupation, rather than an increase in capture from outside the island.

\begin{table*}[t]\centering\small
\caption{Outcome counts for the prescribed exponential decrease of the external nodal-precession rate magnitude. The target is the $\phi=0$ Cassini center; coefficients and initial conditions are specified in the text. Each column uses $192$ uniformly spaced phases. The first row records $\mathcal R_0\to\mathcal R_+$ departures; the remaining rows are mutually exclusive final-state classes diagnosed through $u=2520$. Event histories and final states are counted separately.}\label{tab:decliningoutcomes}
\begin{tabular}{lcc}\hline\hline
Statistic & PN-off & PN-on\\\hline
Departed from the target island into $\mathcal R_+$ & $30/192$ & $26/192$\\
Final libration about the target Cassini center & $162/192$ & $166/192$\\
Final phase circulation & $30/192$ & $26/192$\\
Final libration about another Cassini center or unresolved & $0/192$ & $0/192$\\\hline\hline
\end{tabular}\end{table*}

\begin{figure*}[tp]\centering
\includegraphics[width=0.98\textwidth]{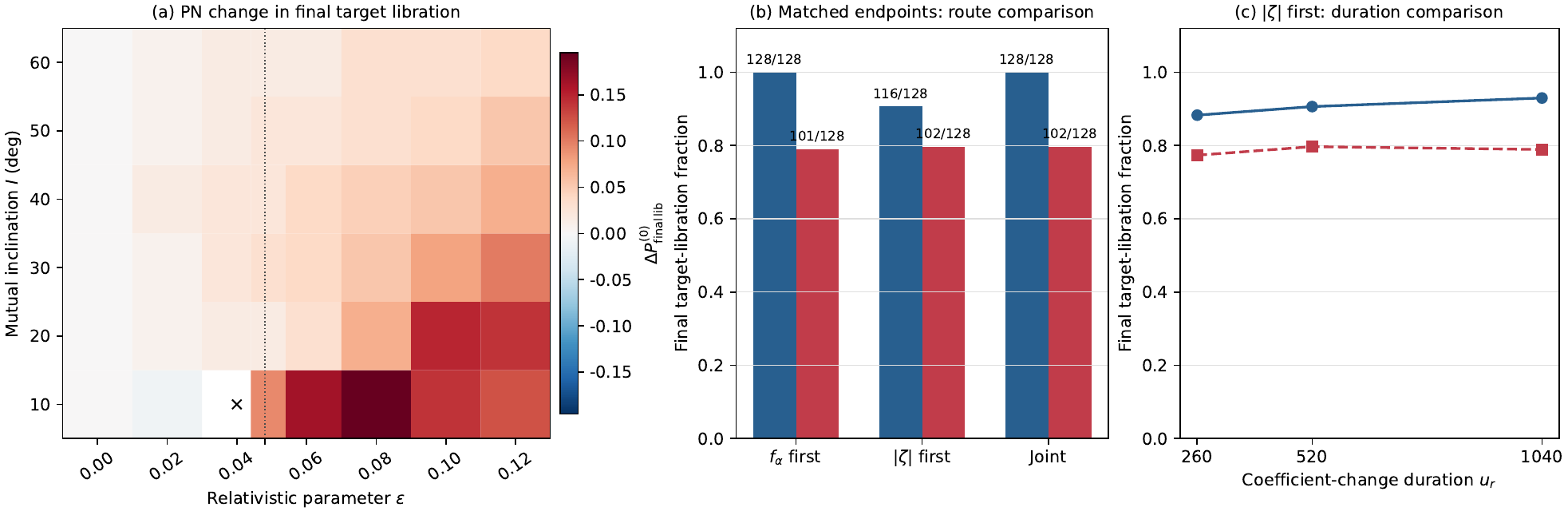}
\caption{Final libration about the target $\phi=0$ Cassini center while external nodal precession weakens. (a) With $f_\alpha=1$, only $|\zeta|$ is weakened along the prescribed exponential path; colors give the PN-on minus PN-off final target-libration fraction across inclination and relativistic strength. The crossed cell contains an unresolved trajectory, so no difference is reported. (b) A separate matched-endpoint experiment evolves both $f_\alpha$ and $\zeta$ and compares an $f_\alpha$-first path, a $|\zeta|$-first path, and a joint change with the same initial coefficients, final coefficients, and total duration. (c) Different durations along the $|\zeta|$-first path in panel (b). Blue and red denote PN-off and PN-on, labels give the numbers of final target librators, and the dotted line marks $\epsilon=\epsilon_{\rm rep}$. All calculations use $\theta_0=45^\circ$ and $N=128$ uniform initial phases; panels (b) and (c) fix $I=20^\circ$. The fractions describe terminal motion for the prescribed phase ensemble and do not require prior capture. Appendix~\ref{app:pathchecks} defines the controlled paths.}\label{fig:decliningtargetsummary}
\end{figure*}

For clarity, define the sampled parameter sets
\begin{equation}
\begin{aligned}
 \mathcal G_\epsilon&=\{0,0.02,0.04,\epsilon_{\rm rep},0.06,0.08,0.10,0.12\},\\
 \mathcal G_I&=\{10^\circ,20^\circ,30^\circ,40^\circ,50^\circ,60^\circ\},\\
 \mathcal G&=\mathcal G_\epsilon\times\mathcal G_I.
\end{aligned}
\label{eq:scan-grids}
\end{equation}
Here $\epsilon_{\rm rep}=0.0480789453$ is the representative relativistic parameter adopted in this paper. The value $\epsilon=0$ defines PN-off, while the seven positive values define PN-on calculations. Figure~\ref{fig:decliningtargetsummary}(a) compares the relativistic change in final libration about the target Cassini center along the prescribed exponential history. At each inclination $I$, every PN-on calculation is compared with a PN-off calculation having the same initial phases and coefficient history; each grid point uses $N=128$ uniform phases integrated through $u=2520$. Color gives $\Delta P_{\rm final\,lib}^{(0)}=P_{\rm final\,lib,on}^{(0)}-P_{\rm final\,lib,off}^{(0)}$, excluding libration about other Cassini centers.

The scan shows a clear but not universal trend. Apart from one masked point containing an unresolved trajectory, $41$ PN-on points can be compared with their PN-off counterparts at the same inclination, and the final target-libration fraction increases at $40$ of them. Thus, for the adopted exponential history and initial-phase measure, the relativistic correction usually leaves more trajectories librating about the target center after the evolution ends. The size of the change nevertheless varies across the grid, showing that the effect depends on both inclination and relativistic strength. Every point in Figure~\ref{fig:decliningtargetsummary}(a) keeps $f_\alpha=1$ and changes only the external nodal-precession parameter from $\zeta=-0.95$ to $-0.25$. The predominance of positive differences therefore establishes a parameter trend along this prescribed path; it does not yet extend to histories in which several coefficients evolve together.

The sole negative cell is $(I,\epsilon)=(10^\circ,0.02)$. Successive matched phase-grid refinements preserve its negative sign, so it is not a simple coarse-grid counting fluctuation; its magnitude, however, remains below one percentage point. This cell therefore demonstrates local parameter dependence rather than a general relativistic suppression of final libration. Appendix~\ref{app:numerics} gives the counts at each resolution, the unresolved trajectory, and the associated numerical errors.

The largest increase in the scan is about $0.195$, whereas the representative point $(I,\epsilon)=(20^\circ,\epsilon_{\rm rep})$ increases by only about $1.6$ percentage points. The response therefore varies too strongly across the grid for one representative point to characterize the full effect. The plotted fraction describes final libration about the specified $\phi=0$ Cassini center; it does not require a preceding inward crossing of the target-island separatrix and cannot by itself be interpreted as a Cassini-capture probability. Directional departure and final motion about other Cassini centers are retained as separate diagnostics but do not enter the target-center result in Figure~\ref{fig:decliningtargetsummary}(a).

To test whether the positive trend above is determined by $I$ and $\epsilon$ alone, Figure~\ref{fig:decliningtargetsummary}(b) introduces a separate two-coefficient experiment with matched endpoints. It retains $I=20^\circ$ and $\epsilon=\epsilon_{\rm rep}$, but unlike the scan in Figure~\ref{fig:decliningtargetsummary}(a), which keeps $f_\alpha=1$, this experiment decreases $f_\alpha$ from $1$ to $0.5$ while changing $\zeta$ from $-0.95$ to $-0.25$. The three paths have the same starting coefficients, ending coefficients, total evolution time, and initial phase ensemble, and differ only in the order of the two changes: the first decreases $f_\alpha$ before weakening $|\zeta|$, the second reverses that order, and the third varies both coefficients throughout the same interval.

Although the three paths share their endpoints, they pass through different sequences of instantaneous phase-space structures. Decreasing $f_\alpha$ weakens classical spin precession and, in PN-on, increases the relative relativistic strength $\epsilon/f_\alpha$. Changing $\zeta$ directly changes the competition between external nodal precession and classical spin precession through $\zeta/f_\alpha=g/\alpha$. The order of the changes therefore alters how the equilibria and separatrices move, as well as the phase at which a trajectory crosses a separatrix and whether it subsequently enters, exits, or remains in the target island. Figure~\ref{fig:decliningtargetsummary}(b) shows that, in this matched-endpoint experiment, all three PN-on final target-libration fractions lie below their PN-off counterparts: $\Delta P_{\rm final\,lib}^{(0)}=P_{\rm final\,lib,on}^{(0)}-P_{\rm final\,lib,off}^{(0)}<0$. This does not conflict with the mostly positive differences in Figure~\ref{fig:decliningtargetsummary}(a): that scan weakens only the external precession, whereas the present experiment also reduces the classical spin-precession coefficient and therefore passes through different instantaneous phase-space structures. Although the three differences are all negative, their absolute values change appreciably with the order of the coefficient variations. The magnitude of the relativistic modification to the terminal statistics is therefore path dependent, and the initial and final coefficients alone do not uniquely determine the final target-libration fraction.

Figure~\ref{fig:decliningtargetsummary}(c) continues the path comparison in panel (b) by testing the evolution duration. It keeps the $|\zeta|$-first, $f_\alpha$-second ordering and varies only the time $u_r$ required to complete the same coefficient changes. PN-on remains below PN-off at all three tested durations, but the difference does not increase or decrease monotonically with $u_r$. A longer ramp changes both the phase at which trajectories encounter the moving separatrix and the dynamical history accumulated beforehand, without supporting a general rule that slower evolution makes the relativistic suppression stronger or weaker. Appendix~\ref{app:pathchecks} gives the exact paths and numerical checks. These quantities are final target-libration fractions for a prescribed initial-phase ensemble, rather than Cassini-capture fractions.

Taken together, the three comparisons in Figure~\ref{fig:decliningtargetsummary} show that, along the prescribed path that weakens only external nodal precession while keeping $f_\alpha=1$, PN-on increases the final target-libration fraction at most sampled parameter points. The experiments that evolve both $f_\alpha$ and $\zeta$ show that this increase does not extend directly to other histories: for the paths tested here, the PN-on fractions instead lie below PN-off. Whether the relativistic correction raises or lowers the final target-libration fraction therefore depends not only on $I$ and $\epsilon$, but also on which coefficients evolve, the order of their changes, and the time over which the changes occur. The relativistic correction cannot be summarized as a universal enhancement or suppression of Cassini libration; each reported difference is conditional on the prescribed coefficient history and initial phase ensemble.

The results above concern departure from the target region and terminal motion while external nodal precession weakens. The next subsection instead considers strengthening external nodal precession, so that trajectories approach the target island from outside, and separately measures capture, retention after entry, recapture, and terminal libration.

\subsection{Cassini Capture and Final Libration during Strengthening External Nodal Precession}\label{sec:capturefixed}
Changes in the external nodal-precession rate may reflect the mass, relative configuration, or mass distribution of the perturbing source. Inclined binary--disc--planet models have examined companion-driven nodal precession of the disc and planetary orbital precession that depends on the disc mass and radial boundaries (\citealt{XiangGruessPapaloizou2014}). These results provide physical context for a changing external torque on the orbital plane. Here, an increase in $|g|$ is prescribed to compare relativistic effects on Cassini capture, post-entry retention, and final libration about the target Cassini center.

To follow how one trajectory enters the target island and then either remains or escapes as external precession strengthens, we first choose $I=20^\circ$, $\theta_0=45^\circ$, $\phi_0=\pi/8$, and $f_\alpha=1$. This representative trajectory starts outside $\mathcal R_0$. PN-off and PN-on use the same initial spin direction and take $\epsilon=0$ and $\epsilon_{\rm rep}$, respectively, with
\begin{equation}
f_\alpha(u)=1,\qquad \zeta(u)=\lambda_{\rm path}(u;600).
\label{eq:capturehistory}
\end{equation}
This history fixes $\alpha=\alpha_{\rm ref}$ while the magnitude of $g=\alpha_{\rm ref}\zeta$ increases as $\zeta$ changes from $-0.03$ to $-0.35$ and then remains constant from $u=600$. It has the same shape of $\lambda(u)$ as Section~\ref{sec:spindownfixed}, but changes a different physical coefficient: $g$ changes here, whereas $\alpha$ changes there. The two experiments can therefore pass through different instantaneous phase-space structures even when their precession-rate ratios follow the same profile, and they should not be treated as the same dynamical history.

\begin{figure*}[tp]
\centering\includegraphics[width=0.98\textwidth,height=.60\textheight,keepaspectratio]{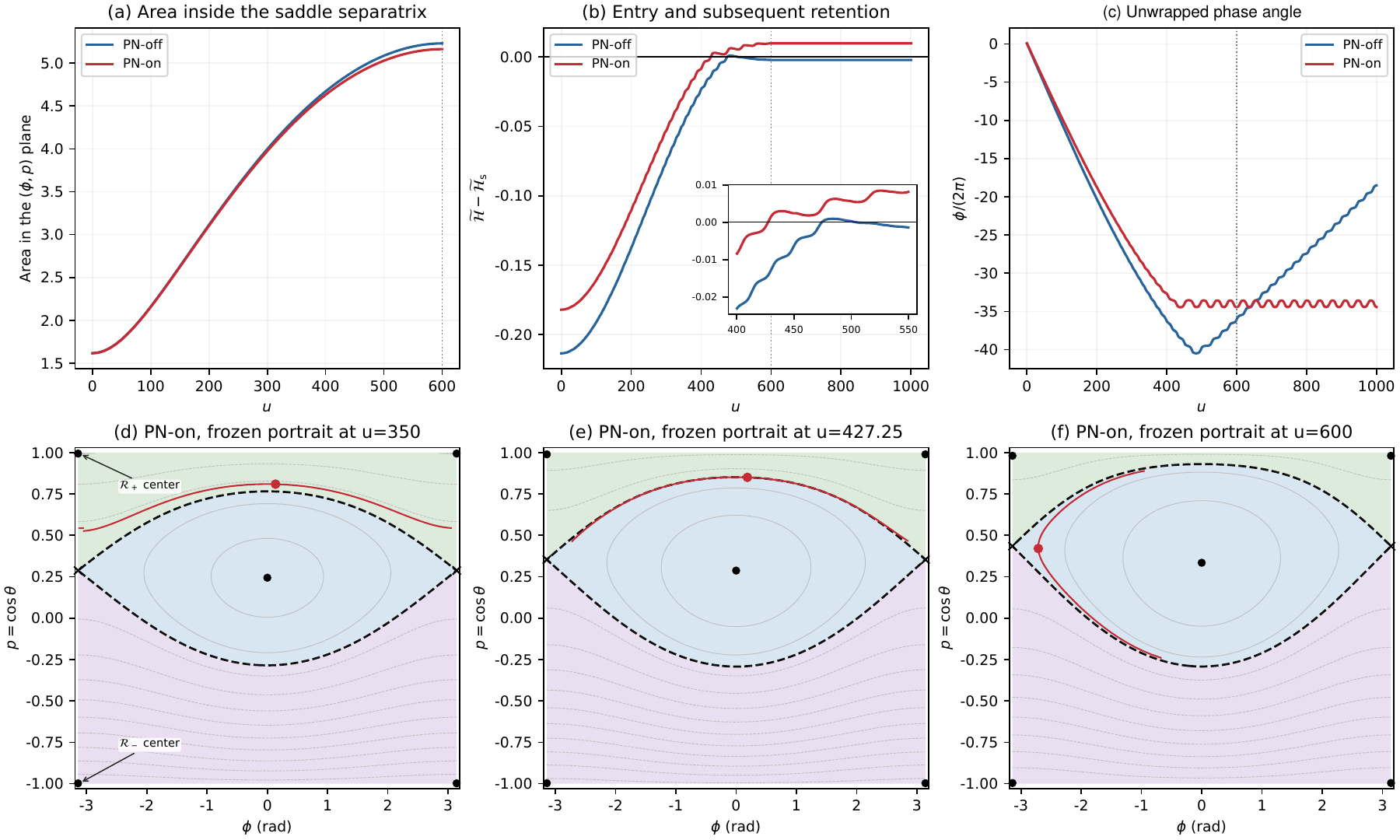}
\caption{Entry and departure of a representative trajectory as external precession strengthens. The calculation follows Equation~(\ref{eq:capturehistory}) with $I=20^\circ$, $\theta_0=45^\circ$, $\phi_0=\pi/8$, and $u_r=600$; blue and red denote PN-off and PN-on. The top row shows the target-island area, the trajectory energy relative to the instantaneous saddle, and the unwrapped phase angle $\phi$. The inset in panel (b) resolves PN-off entry and subsequent departure, and the dotted line marks the end of the ramp. The bottom row shows PN-on phase portraits before entry, near entry, and after the coefficients become constant. Light blue, light green, and light purple denote $\mathcal R_0,\mathcal R_+,$ and $\mathcal R_-$; dashed contours, dots, and crosses mark the separatrix, elliptic Cassini equilibria, and hyperbolic saddles. Arrows in panel (d) identify the $\mathcal R_+$ and $\mathcal R_-$ centers. The endpoints $\phi=-\pi$ and $\pi$ are the same periodic boundary, so matching endpoint markers are copies of one equilibrium. The red dot is the trajectory state, and the short red segment covers the surrounding $8$ time units.}\label{fig:capturefixed}
\end{figure*}

Figure~\ref{fig:capturefixed} shows the expanding separatrix sweeping across the initially external trajectory. The PN-on trajectory remains in the target island after entry, whereas the PN-off trajectory crosses the separatrix again and becomes a phase circulator. Its energy relative to the instantaneous saddle changes consistently with this departure, linking the different outcomes to the local dynamics of separatrix crossing. Panel (c) unwraps the phase angle by adding or subtracting $2\pi$ whenever the trajectory crosses a periodic boundary. Bounded back-and-forth phase libration can then be distinguished directly from circulation that continually accumulates complete phase cycles. The target-island areas grow substantially and remain similar in the two models, so the overall area growth alone does not determine whether a particular phase remains after entry. The selected phase illustrates this mechanism rather than the retained fraction of the ensemble. Exact island areas, crossing times, terminal energy gaps, and numerical checks are reported in Appendix~\ref{app:numerics}.

\begin{figure*}[tp]\centering
\includegraphics[width=0.72\textwidth]{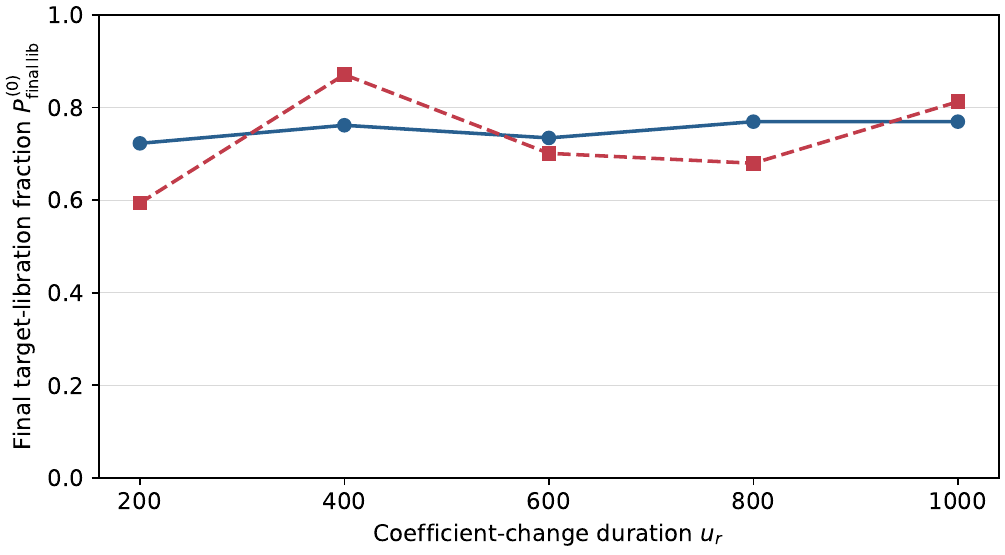}
\caption{Fraction retained through the terminal diagnostic after entry into the target island as external precession strengthens, shown against ramp duration $u_r$. The calculations fix $I=20^\circ$, $\theta_0=45^\circ$, and $f_\alpha=1$, and use the same $N=512$ uniform phases and the same endpoints of $\zeta$. Blue and red denote PN-off and PN-on; line segments connect only the computed durations. Every phase starts outside the target island and enters at least once in both models, so the difference measures post-entry retention or departure. Extended integrations confirm target-center libration for retained trajectories and continued circulation for departed trajectories.}\label{fig:captureprob}
\end{figure*}

The representative trajectory identifies the mechanism for post-entry retention and escape, but it says nothing about the fraction of the full phase ensemble that follows either outcome. We therefore keep $I=20^\circ$, $\theta_0=45^\circ$, and $f_\alpha=1$, prescribe $\zeta(u)=\lambda_{\rm path}(u;u_r)$ from $-0.03$ to $-0.35$, and use $N=512$ uniformly spaced phases, $\phi_{0,j}=2\pi j/N$ for $j=0,\ldots,N-1$. PN-off and PN-on again take $\epsilon=0$ and $\epsilon_{\rm rep}$, respectively. Only the ramp duration changes, with $u_r=200,400,600,800,$ and $1000$. Every phase starts outside the target island and enters at least once in both models, so Figure~\ref{fig:captureprob} compares retention after entry rather than the occurrence of first entry.

The relativistic effect on post-entry retention changes with the ramp duration. PN-on retains a larger fraction than PN-off for some durations but a smaller fraction for others. At $u_r=400$, for example, the PN-on fraction is about $11$ percentage points higher; at $u_r=600$, it is about $3$ percentage points lower. This sign reversal shows why the representative trajectory retained only in PN-on cannot be generalized into a claim that relativity always favors retention. Here the endpoints are fixed and only the time scale along one coefficient path changes, whereas Section~\ref{sec:decliningpaths} tests different orders of changing two coefficients. Refinement to $N=1024$ at $u_r=400$ preserves the sign. Complete counts and the refinement check are given in Appendices~\ref{app:pathchecks} and~\ref{app:numerics}.

After the ramp, the coefficients are first held fixed for an $800$-unit diagnostic and then every trajectory is extended through $u=7000$. The long integration covers at least three terminal return cycles and verifies that the phase coordinate remains usable. Only two final motions occur in the listed ensembles: libration about the target Cassini center and phase circulation. We find no libration about another center, recapture after departure, or unresolved trajectory. Every phase classified as continuously retained in the shorter diagnostic remains a target-center librator, and every departed phase remains a circulator. For these phase-by-phase-verified ensembles only, continuous retention, total final capture, and final target libration have identical counts, while the recapture count is zero. This equality does not carry over automatically to other parameter points or coefficient histories, where the four outcomes must be classified separately. Appendix~\ref{app:pathchecks} gives the complete terminal counts and long-term check. The fractions are conditional on the prescribed phase ensemble and coefficient history. Because the uniform phase grid is deterministic quadrature, refinement differences are not interpreted as random-sampling confidence intervals.

Figures~\ref{fig:capturefixed} and~\ref{fig:captureprob} connect the single-trajectory mechanism to the phase-ensemble statistics. Entry into an expanding target island does not guarantee continued retention. The final target-libration fraction depends on the initial inclination and relativistic parameter, but also on which coefficients change, the path they follow, and the duration of that change. Section~\ref{sec:commonhistorymap} next compares three histories on a different common parameter grid; because their endpoints differ from those used here, their counts are not combined with this experiment.

\FloatBarrier
\Needspace{10\baselineskip}
\section{Cassini Capture, Final Libration, and Relativistic Effects across Parameter Space}\label{sec:captureprob}
Section~3 examines three controlled histories: a decrease in the stellar spin-precession coefficient, a decrease in the magnitude of external nodal precession, and an increase in that magnitude. These examples show that the relativistic differences in whether trajectories remain in the target Cassini libration region after entry, and in how many still librate about the target Cassini center after the coefficients stop changing, depend on how the coefficients change. We therefore vary the relativistic parameter $\epsilon$ and inclination $I$ and compare PN-on with PN-off using the same initial phases at each parameter point. We separately count first entry, continuous retention, recapture after exit, total final capture, and final libration about the target Cassini center, then examine each trajectory's energy relative to the instantaneous saddle to explain retention and exit after entry. All fractions are conditional on the specified initial-phase ensemble and controlled coefficient histories.

\begin{table*}[t]
\centering\small
\caption{Computational setup for the three coefficient histories on the common parameter grid. All histories use the $\mathcal G$ grid in Equation~(\ref{eq:scan-grids}), $\theta_0=45^\circ$, and $N=256$ uniformly spaced initial phases. The changing coefficient follows $h(q)=3q^2-2q^3$, with $q=\min(u/520,1)$. Both coefficients are held at their terminal values after $u=520$, and each trajectory is then integrated for another $2400$ time units. PN-off uses $\epsilon=0$, whereas PN-on uses the corresponding positive value in $\mathcal G_\epsilon$.}
\label{tab:commonhistorysetup}
\begin{tabular}{lccccc}
\hline\hline
History & $f_{\alpha,0}$ & $f_{\alpha,{\rm end}}$ & $\zeta_0$ & $\zeta_{\rm end}$ & Varied coefficient\\
\hline
Weaker stellar spin precession & $1$ & $0.5$ & $-0.25$ & $-0.25$ & $f_\alpha$\\
Weaker external nodal precession & $1$ & $1$ & $-0.25$ & $-0.125$ & $\zeta$\\
Stronger external nodal precession & $1$ & $1$ & $-0.25$ & $-0.375$ & $\zeta$\\
\hline\hline
\end{tabular}
\end{table*}

\subsection{Capture and Final Libration as Spin or Nodal Precession Changes}\label{sec:commonhistorymap}
Table~\ref{tab:commonhistorysetup} summarizes the three common-grid histories. Each begins at $(f_\alpha,\zeta)=(1,-0.25)$, uses the same normalized excursion, change duration, initial-phase ensemble, and final diagnostic duration, and varies only one of $f_\alpha$ or $\zeta$. Weakening and strengthening the external precession lead to different terminal values, so their outcome difference cannot be attributed to the direction of change alone. At each inclination, paired PN-off and PN-on calculations use identical initial phases, $\phi_{0,j}=2\pi j/N$ for $j=0,\ldots,N-1$.

We sample the phase-space structure at $101$ times along each change. All $48$ parameter combinations initially have a saddle, and the target $\phi=0$ center exists at the sampled times. When the spin-precession coefficient decreases, $33$ combinations have no saddle at $u=520$, when the coefficient change ends; a final separatrix can no longer assign their region. We first check phase winding, turning motion, and coordinate-pole proximity over the subsequent constant-coefficient integration. For trajectories satisfying the libration-motion criterion, we then compare the time-averaged spin vector with the directions of the target and other elliptic Cassini centers. If the dot product with the target center exceeds that with every other center by at least $0.05$, we assign libration about the target. If another center exceeds the target by at least $0.05$, we assign libration about that center; smaller differences leave the center unidentified. Appendix~\ref{app:numerics} gives the equilibrium directions and dot-product calculation. The dot-product comparison only identifies the center of a trajectory already classified as librating; it does not independently establish libration or capture.

\begin{figure*}[t]
\centering\includegraphics[width=0.98\textwidth]{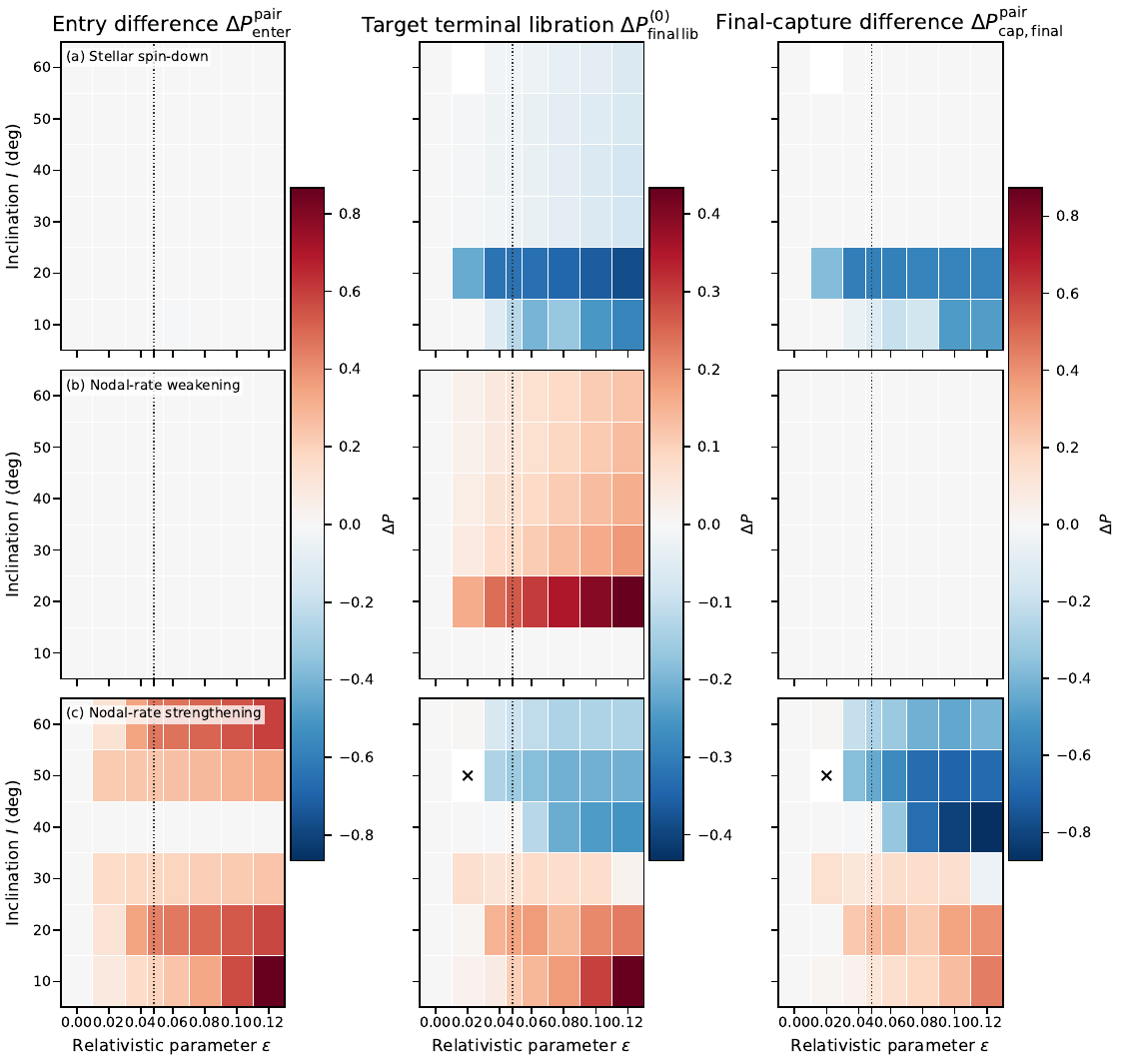}
\caption{Relativistic changes in capture and terminal Cassini libration for three controlled coefficient histories. Rows show a decrease in stellar spin precession, weakening of the external nodal-precession rate magnitude, and strengthening of that magnitude; columns give the entry-fraction difference $\Delta P_{\rm enter}^{\rm pair}$, target-center terminal-libration difference $\Delta P_{\rm final\,lib}^{(0)}$, and total final-capture difference $\Delta P_{\rm cap,final}^{\rm pair}$. The third column includes both continuous retention from first entry and recapture after an exit. Capture and final-capture fractions use the phases initially outside $\mathcal R_0$ in both PN realizations as the common denominator; terminal-libration fractions use all $N=256$ phases. Each cell is one $(\epsilon,I)$ pair; the grid and histories are specified in Section~\ref{sec:commonhistorymap}. The dotted vertical line marks $\epsilon=\epsilon_{\rm rep}$. Cells with unresolved terminal classifications are left blank; the strengthening cell $(I,\epsilon)=(50^\circ,0.02)$ is marked by a cross and masked in the second and third columns because its terminal classification is sensitive to the diagnostic sampling interval. The three histories share their initial coefficients and normalized excursion, but the external-precession weakening and strengthening histories end at different $\zeta$. Differences are conditional on the stated uniform phase ensemble and prescribed histories, not population-wide capture probabilities.}
\label{fig:commonhistorymap}
\end{figure*}

Capture is counted only for phases initially outside the target island $\mathcal R_0$ in both paired PN runs and requires an observed outside-to-inside crossing while the saddle separatrix exists. The fraction finally librating about the target Cassini center instead uses all $256$ initial phases and requires sustained libration about the tracked $\phi=0$ Cassini center after the coefficients stop changing; it does not require prior capture. For this paired scan, define
\begin{equation}
 \begin{array}{@{}l@{\qquad}l@{}}
 P_{\rm enter}^{\rm pair}=\dfrac{N_{\rm enter}^{\rm pair}}{N_{\rm out}^{\rm pair}},
 &P_{\rm final\,lib}^{(0)}=\dfrac{N_{\rm final\,lib}^{(0)}}{N},\\[6pt]
 P_{\rm cont,final}^{\rm pair}=\dfrac{N_{\rm cont}^{\rm pair}}{N_{\rm out}^{\rm pair}},
 &P_{\rm recap,final}^{\rm pair}=\dfrac{N_{\rm recap}^{\rm pair}}{N_{\rm out}^{\rm pair}},\\[6pt]
 \multicolumn{2}{@{}l}{P_{\rm cap,final}^{\rm pair}
 =P_{\rm cont,final}^{\rm pair}+P_{\rm recap,final}^{\rm pair}.}
 \end{array}
 \label{eq:commonhistoryfractions}
\end{equation}
Here $N_{\rm out}^{\rm pair}$ is the intersection of phases initially outside $\mathcal R_0$ in both PN runs; $N_{\rm enter}^{\rm pair}$ counts phases with at least one entry from that intersection; $N_{\rm final\,lib}^{(0)}$ counts terminal librators about the target $\phi=0$ Cassini center among all $N$ phases; $N_{\rm cont}^{\rm pair}$ counts trajectories retained from their first entry; and $N_{\rm recap}^{\rm pair}$ counts trajectories that exit at least once, reenter, and remain target-center librators after their last entry. The latter two classes are disjoint. The superscript $\mathrm{pair}$ marks the common initially external denominator, unlike the full-ensemble denominator in equation~(\ref{eq:finalcapturefractions}). Table~\ref{tab:commonhistoryfiducial} gives paired counts at $I=20^\circ$ and $\epsilon=\epsilon_{\rm rep}$; no recapture occurs at this point, so final capture equals continuous retention from first entry. Figure~\ref{fig:commonhistorymap} maps the PN-on minus PN-off differences over the common grid. We use the convention $\Delta P_X=P_{X,{\rm on}}-P_{X,{\rm off}}$ throughout. Across the $42$ positive-$\epsilon$ cells in each history, $\Delta P_{\rm enter}^{\rm pair}$ ranges from $-0.0078$ to $0$ for spin-precession decrease, is zero for all sampled weakening cases, and ranges from $0$ to $0.866$ for strengthening. The target-center terminal-libration difference $\Delta P_{\rm final\,lib}^{(0)}$ ranges from $-0.383$ to $0$ for spin decrease (excluding the one unresolved cell), from $0$ to $0.434$ for weakening, and from $-0.258$ to $0.434$ for strengthening.

The phase-resolved crossing records show that an entry--exit--reentry history can occur as the magnitude of external nodal precession strengthens; the spin-precession-decrease and external-precession-weakening grids contain no confirmed final recapture. A reproducible PN-on example occurs at $(I,\epsilon)=(50^\circ,0.02)$ and $\phi_0/\pi=0.796875$. The standard output records inward crossings at $u=326.5$ and $345.5$ and an intervening exit at $u=339.5$; halving both the output interval and maximum step gives $326.5$, $345.5$, and $339.25$, while preserving terminal libration about the target center. Recapture after an exit can therefore contribute to final Cassini capture, so continuous retention from first entry is not the only possible history. Some other trajectories at this parameter cell change their terminal libration/circulation assignment when the diagnostic sampling interval is reduced. We consequently mask this cell in the terminal-state and recapture heatmaps and do not use its ensemble fractions quantitatively. The standard scan also contains trajectories with two or more exits, but none is confirmed to remain captured at the end; this sampled absence does not exclude multiple-exit recapture elsewhere. No inward capture is detected anywhere in the sampled external-precession-weakening grid, although its terminal target-center libration fraction can be nonzero; at the tabulated point, PN-on has $69/256$ final target librators despite zero captures. Terminal Cassini libration therefore does not imply a preceding capture. All fractions are conditional on the stated phase grid and coefficient histories.

\begin{table*}[t]\centering\small
\caption{Representative paired counts from the common-grid scan at $I=20^\circ$ and $\epsilon=\epsilon_{\rm rep}$. Capture and final capture use the $N_{\rm out}=139$ phases initially outside $\mathcal R_0$ in both PN runs; final target-Cassini libration uses all $N=256$ initial phases. No recapture is detected at this point, so final capture equals continuous retention from first entry.}
\label{tab:commonhistoryfiducial}
\resizebox{\textwidth}{!}{%
\begin{tabular}{llccc}
\hline\hline
Coefficient history & Model & Entry $N_{\rm enter}^{\rm pair}/N_{\rm out}^{\rm pair}$ & Final capture $N_{\rm cap,final}^{\rm pair}/N_{\rm out}^{\rm pair}$ & Final target libration $N_{\rm final\,lib}^{(0)}/256$\\
\hline
Stellar spin-precession decrease & PN-off & $139/139$ & $83/139$ & $193/256$\\
 & PN-on & $139/139$ & $0/139$ & $111/256$\\
External nodal-precession weakening & PN-off & $0/139$ & $0/139$ & $0/256$\\
 & PN-on & $0/139$ & $0/139$ & $69/256$\\
External nodal-precession strengthening & PN-off & $78/139$ & $57/139$ & $168/256$\\
 & PN-on & $139/139$ & $96/139$ & $213/256$\\
\hline\hline
\end{tabular}
}
\end{table*}

\subsection{Saddle-Energy Differences Explain Retention and Escape}\label{sec:retentionmechanism}
To test whether the higher PN-on retention at $u_r=400$ is caused by limited phase resolution or a short diagnostic, we increase the phase grid to $1024$ and continue the saved trajectories through $u=7000$. Both ensembles enter the target island, but fewer PN-on trajectories subsequently leave, giving a terminal retained fraction 11.33 percentage points above PN-off; the corresponding target-libration counts are $893/1024$ and $777/1024$. Phase-by-phase comparison also shows that relativity does not affect every initial phase in the same direction: some phases are retained only in PN-on, whereas others are retained only in PN-off. The extension leaves the final classifications unchanged and reveals neither recapture nor libration about another center. The net difference therefore reflects a redistribution of retained regions in phase space rather than a uniform stabilizing action on all trajectories.

The reason a particular trajectory stays or leaves can be traced through its energy relative to the instantaneous saddle. In the fixed-axis model define $\Delta_{\rm sep}=\widetilde{\mathcal H}-\widetilde{\mathcal H}_{\rm s}$ as in equation~(\ref{eq:declininggap}). Along a Hamiltonian trajectory, the energy changes only through the explicit time dependence. At the saddle, derivatives with respect to its coordinates vanish. With $f_\alpha$, $\epsilon$, and $I$ fixed, subtracting the two energy derivatives gives
\begin{equation}
 \Delta_{\rm sep}'=-\zeta'\bigl(\boldsymbol s\cdot\boldsymbol k-\boldsymbol s_{\rm s}\cdot\boldsymbol k\bigr),
 \label{eq:fixed_margin_rate}
\end{equation}
where $\boldsymbol s_{\rm s}$ is the instantaneous saddle direction in the orbit-precessing frame. More generally, if $f_\alpha$, $\epsilon$, and $\zeta$ all vary with time, then
\begin{equation}
 \Delta_{\rm sep}'=-\frac{f_\alpha'}{2}(p^2-p_{\rm s}^2)
 +\epsilon'(p-p_{\rm s})
 -\zeta'(\boldsymbol s\cdot\boldsymbol k-\boldsymbol s_{\rm s}\cdot\boldsymbol k).
 \label{eq:general_gap_rate}
\end{equation}

While the saddle branch remains smooth, a trajectory that has entered the target island loses energy margin relative to the separatrix whenever its energy difference from the instantaneous saddle decreases. If that difference continues to fall to zero, the trajectory crosses the separatrix again and leaves the target island. The relativistic correction changes the directions and phases of both the actual trajectory and the instantaneous saddle, thereby changing how this energy margin grows or shrinks with time. Island area alone therefore does not determine whether a trajectory escapes.

\begin{figure*}[tp]
\centering\includegraphics[width=0.95\textwidth,height=.60\textheight,keepaspectratio]{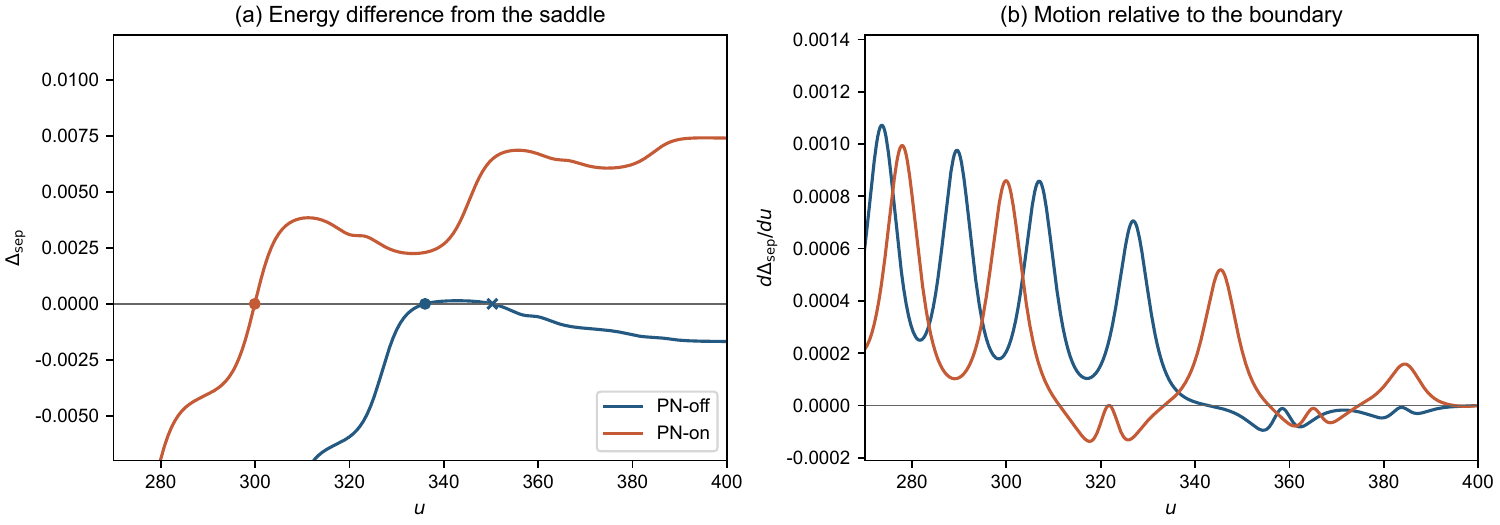}
\caption{Fixed-axis paired trajectories at $u_r=400$, $\phi_0/\pi=1.08984375$. Left: instantaneous saddle-energy difference. Right: its rate. Circles mark entry and crosses mark exit; blue and orange denote PN-off and PN-on. The example is the median phase among outcomes retained only with PN-on; fractions use all $1024$ phases.}\label{fig:retention400}
\end{figure*}

Figure~\ref{fig:retention400} illustrates this distinction for the paired trajectories with $\phi_0/\pi=1.08984375$. PN-off enters the target island at $u\simeq336.03$. Its largest positive energy difference after entry is only $1.42\times10^{-4}$; the energy margin then decreases and reaches zero again at $u\simeq350.30$, when the trajectory crosses the separatrix and leaves the island. PN-on enters at $u\simeq299.93$ and remains in the target island, ending with $\Delta_{\rm sep}=7.40\times10^{-3}$. The PN-off terminal value is instead $-1.68\times10^{-3}$, consistent with its departure from the island. The PN-on energy margin also decreases during part of the evolution, but $\Delta_{\rm sep}$ remains positive and never reaches zero again, so no second separatrix crossing occurs. We selected this trajectory from the initial phases retained only in PN-on by sorting them by $\phi_0$ and taking the middle member; it was not chosen to maximize the contrast between the two models. After the coefficients stop changing, equation~(\ref{eq:fixed_margin_rate}) gives $\Delta_{\rm sep}'=0$, so the energy difference relative to the saddle remains constant. The PN-on trajectory then follows a closed contour of the final, time-independent Hamiltonian and stays inside the target island. This retention is a consequence of the conservative energy-contour structure, not dissipation or attraction toward the Cassini center.

\clearpage
\section{Physical Interpretation and Scope}\label{sec:discussion}
Relativity shifts fixed-axis equilibria and center--saddle thresholds, but these static changes do not by themselves determine capture or retention. The outcome also depends on the phase at which a trajectory meets the moving separatrix and on the coefficient history accumulated beforehand. The duration scan already shows that one path can produce PN-on minus PN-off differences of opposite signs at different ramp times.

A second matched-endpoint experiment shows that the path itself can also change the sign. For a controlled change from $(f_\alpha,\zeta)=(1,-0.03)$ to $(0.5,-0.20)$, PN-on gives a lower terminal target-libration fraction along both sequential paths but a higher fraction when the two coefficients vary jointly. At $u_r=800$, the three differences are approximately $-23$, $-16$, and $+11$ percentage points, and phase-grid refinement preserves their signs. The relativistic term does not have a fixed effect on the terminal fraction. Its sign and magnitude depend on the coefficient history used to reach the endpoint. The weakening and strengthening matched-endpoint experiments use different endpoints, so their differences cannot be attributed solely to path shape. Appendix~\ref{app:pathchecks} gives the exact paths and numerical checks.

The three coefficient histories show why entry and terminal motion must be kept separate. When classical spin precession decreases, every PN-on trajectory enters the target island, yet none remains in terminal target libration; more entry therefore does not guarantee more retention. When external nodal precession weakens, the initial phase space has no target-island saddle separatrix available for inward crossing. In this experiment, an $\mathcal R_0\to\mathcal R_+$ crossing is departure from the target island, whereas the reverse $\mathcal R_+\to\mathcal R_0$ crossing is a return or entry. We count the two directions separately, and call a reverse crossing capture only when the trajectory starts outside the target island and satisfies the complete capture criteria. No target-island capture is detected in this experiment, although some trajectories still end in libration about the target Cassini center. Terminal libration therefore does not imply a preceding capture. When external nodal precession strengthens, all initial phases enter from outside and the PN difference arises mainly through subsequent escape and retention. At the representative point of the common-start scan, PN-on raises both capture and terminal target libration, but the duration scan shows that this increase is not shared by every history. The separate experiments also use different endpoints and sample sizes, so their fractions should not be ranked as outcomes of one common evolution.

The phase-resolved record provides a concrete example of entry, exit, and reentry followed by target-center libration. Total final capture must therefore include both continuous retention after first entry and recapture after an exit. The representative recrossing survives step refinement, whereas the ensemble terminal classification at that parameter cell is sensitive to diagnostic sampling. The trajectory establishes that recapture can occur, but the associated ensemble fraction is not used as quantitative evidence. The three diagnostics answer different questions: the instantaneous phase portrait tells us whether a separatrix is available, the trajectory record tells us whether a particular crossing occurs, and the long-term integration tells us whether the final motion is libration or circulation.

\subsection{Physical Scaling of the Parameters and Timescales}
One calibration uses $M_\star=M_\odot$, $m_p=M_{\rm J}$, $R_\star=R_\odot$, $a=0.05$~au, stellar rotation period $30$~days, $k_I=0.06$, and $k_q/k_I=0.05$. These are chosen inputs, not fitted parameters. Substitution into equation~(\ref{eq:alpha}) gives the classical spin-precession coefficient $\alpha\simeq1.3963\times10^{-13}\ {\rm s}^{-1}$. We identify this value at $f_\alpha=1$ with the reference frequency, $\alpha_{\rm ref}\equiv\alpha(f_\alpha=1)$. It follows that $\alpha_{\rm ref}^{-1}\simeq2.27\times10^5$~yr, while equation~(\ref{eq:nu}) gives the representative relativistic parameter $\epsilon_{\rm rep}$ used above. The external angular momentum and external torque are independent inputs of the controlled model; matching one does not demonstrate that an actual companion supplies the other.

For $m_p\ll M_\star$, equations~(\ref{eq:alpha}) and (\ref{eq:nu}) yield
\begin{equation}
 \epsilon\simeq\frac{4k_I}{3k_q}
 \frac{(GM_\star)^{3/2}a^{1/2}}
      {c^2R_\star^3\Omega_\star}.\label{eq:epsscale}
\end{equation}
The leading planet-mass dependence cancels from this ratio. At fixed mass, radius, and structure, faster stellar rotation reduces the relative PN contribution. A larger stellar radius also reduces it strongly. The value of $\epsilon$ adopted here therefore cannot be assigned to a young disk-bearing star without checking its structure and rotation. These scalings follow from equation~(\ref{eq:epsscale}).

For equation~(\ref{eq:ratiohistory}), $u_r=600$ corresponds to about $136$~Myr under this calibration. The two examples reach the same ratio endpoint either by reducing classical spin precession to $3/35$ of its initial value or by increasing the external nodal-rate magnitude by a factor of $35/3$. These are dimensional translations of prescribed inputs. Only with fixed stellar mass, radius, structure, and orbital parameters does equation~(\ref{eq:alpha}) give $\alpha\propto\Omega_\star$; under that additional assumption, the chosen $30$-day rotation period would become about $350$ days. We do not calculate an astrophysical mechanism that realizes these endpoints and duration together.

Under this calibration, one dimensionless time unit corresponds to about $2.27\times10^5$~yr. The change timescale $\tau=40$ in the representative weakening-precession experiment therefore corresponds to about $9.1$~Myr, and the stopping time $u_s=520$ to about $118$~Myr. The continued integration after the coefficients stop changing is used only to classify the terminal motion of the fixed-coefficient system; its duration does not represent a physical lifetime over which the star, disk, or external perturber must remain unchanged.

\subsection{Controlled Histories and Physical Systems}
Previous studies show that the magnitude of nodal precession can increase during several kinds of physical evolution. In a disk--planet system torqued by an inclined binary companion, accretion and the outward expansion of disk material change the mass-weighted companion torque and can gradually accelerate the coherent precession of the disk and its embedded planet \citep{XiangGruessPapaloizou2014}. In multiplanet systems, inward or convergent migration decreases orbital separations and strengthens secular coupling, thereby increasing nodal frequencies; successive capture into mean-motion resonances can also produce discrete changes in the nodal eigenfrequencies \citep{XuFabrycky2021,MillhollandEtal2024,LuEtal2025}. These studies provide plausible physical origins for an increase in $|g|$, but the same processes also change the disk mass distribution, planetary semimajor axes, planet--planet coupling, or resonant architecture. The smooth strengthening imposed here therefore isolates the dynamical effect of increasing nodal precession; it is not a self-consistent representation of any one of those evolutionary processes.

We fix the semimajor axis and all angular-momentum magnitudes and prescribe the torque-coefficient histories, so that paired PN-off and PN-on integrations can be compared under the same inputs. This comparison determines how the relativistic term changes entry, retention, and final libration along a specified path, but not how often a physical system selects that path. A physical disk--planet model must evolve the disk mass and radial structure, planetary migration, external torques, angular-momentum exchange, and coherent disk orientation together; a decrease in $f_\alpha$ likewise cannot by itself represent stellar contraction or magnetic braking. In addition, the fixed-axis approximation holds the inclination $I$ of the inner orbit relative to the external axis constant and treats the nodal rate $g(t)$ as an independent input. It therefore omits orbital back-reaction and the response of $g$ to the instantaneous geometry. This omission is especially relevant for an external axisymmetric quadrupole torque with $g\propto\cos I$ when $I$ changes appreciably; that feedback requires a finite-angular-momentum model in which the stellar spin, inner orbit, and external angular-momentum direction evolve together. Orbital averaging further requires a nearly circular inner orbit and an orbital period much shorter than the secular precession timescale. The reported phase fractions are consequently conditional on the adopted initial measure and coefficient histories, rather than occurrence rates that can be compared directly with an observed obliquity distribution.
\section{Conclusions}\label{sec:conclusions}
This study establishes how leading-order relativistic spin precession affects Cassini phase-space structure and the outcomes of separatrix crossings when the external axis is held fixed. We used paired PN-off and PN-on trajectories with the same initial directions and prescribed three coefficient histories: a decrease in classical stellar-spin precession, a decrease in the magnitude of external nodal precession, and an increase in that magnitude. The calculations distinguish entry, retention, recapture, and terminal motion; they are not intended to reproduce a complete model of stellar or disk evolution.

For frozen coefficients, the relativistic term displaces the Cassini equilibria, the separatrix, and the center--saddle coalescence threshold on the target branch. At $I=20^\circ$ and $\epsilon=0.048079$, for example, the directly calculated displacement of the critical parameter is $0.03372$. Relativity changes the parameter interval in which the target libration island exists. Whether a trajectory is captured still depends on its phase at the moving separatrix and on the coefficient history that brought it there.

Across the controlled histories, relativity sometimes raises and sometimes lowers the terminal target-libration fraction. The sign is determined jointly by $I$, $\epsilon$, the coefficients that evolve, their order of variation, and the duration of the evolution.

Coefficient histories with the same initial and final values can yield different, and even oppositely signed, PN-on minus PN-off differences. The relativistic contribution therefore cannot be characterized from the endpoints alone as a universal enhancement or suppression of Cassini capture. The energy margin relative to the instantaneous saddle provides a local dynamical interpretation of this path dependence. After a trajectory enters the target island, a decreasing margin signifies approach to the separatrix; if the margin reaches zero, the trajectory crosses the separatrix and leaves the island. Relativity changes the directions and phases of the trajectory and the instantaneous saddle. The resulting change in energy margin shifts when entry, escape, and re-entry occur. The phase-resolved integrations confirm that a trajectory can leave the island, cross the surviving separatrix inward again, and finish in target-center libration. Once the coefficients become constant, the energy margin is conserved and an enclosed trajectory follows a closed contour of the final autonomous Hamiltonian. Its continued libration is a consequence of conservative phase-space geometry, rather than dissipative attraction toward the Cassini center.

The calculations require separate diagnostics for first entry, continuous retention after first entry, recapture following an exit, total final capture, and terminal target-center libration. Capture requires an inward crossing from outside the target island while its separatrix exists; terminal libration describes only the motion after the coefficients have stopped evolving. These measures are therefore not interchangeable. All fractions reported here are conditional on the adopted initial-phase ensemble and prescribed coefficient histories and should not be interpreted as occurrence rates for planetary systems. The fixed-axis model holds the orbit-to-external-axis inclination and the angular-momentum magnitudes fixed and treats the nodal precession rate as an imposed input. It consequently omits orbital back-reaction, geometrical feedback on the precession rate, and self-consistent disk and stellar evolution. The fixed-axis calculation provides a controlled benchmark for separating the relativistic shift of the static phase-space structure from the history dependence of actual capture. The same distinction is needed when the orbital and spin angular momenta are allowed to exchange.

\begin{acknowledgments}
We thank Prof. Dong Lai of Shanghai Jiao Tong University and Prof. Man Hoi Lee of the University of Hong Kong for helpful discussions. This work was supported by the National Natural Science Foundation of China (Grant No. 12673086). Hui Zhang acknowledges support from the 100 Talents Programme of the Chinese Academy of Sciences.
\end{acknowledgments}

\section*{AI Assistance Disclosure}
OpenAI Codex assisted with English-language drafting, literature checking, numerical-program development, and preparation of plotting scripts.

\FloatBarrier
\appendix
\renewcommand{\theHequation}{appendix.\thesection.\arabic{equation}}
\section{Spin Torques and the Rotating Frame}\label{app:torque_derivation}\label{app:H}
This appendix assumes circular-orbit averaging, weak fields, slow motion, and one stellar spin. The inner orbit precesses at prescribed $g$ without spin feedback.
\subsection{The Stellar Rotational Quadrupole}
Let $x\equiv\boldsymbol s\cdot\boldsymbol l=\cos\theta$, let $\boldsymbol r=r\hat{\boldsymbol r}$ point from the star to the planet, and let $\cos\psi=\boldsymbol s\cdot\hat{\boldsymbol r}$. The stellar axisymmetric potential per unit planet mass, through quadrupole order, is
\begin{equation}
 \Phi_\star(r,\psi)=-\frac{GM_\star}{r}
 \left[1-J_{2,\star}\left(\frac{R_\star}{r}\right)^2P_2(\cos\psi)\right],
 \qquad P_2(y)=\frac{3y^2-1}{2}.
 \label{eq:app_Qpotential}
\end{equation}
Here $\Phi_{J_2}$ denotes the part of $\Phi_\star$ proportional to $J_{2,\star}$. For a circular orbit, $r=a$ and $\hat{\boldsymbol r}$ samples the plane perpendicular to $\boldsymbol l$. The projection of $\boldsymbol s$ onto this plane has squared length $1-x^2$, so orbital averaging gives
\begin{align}
 \left\langle(\boldsymbol s\cdot\hat{\boldsymbol r})^2\right\rangle
 &=\frac{1-x^2}{2},\nonumber\\
 \left\langle P_2(\boldsymbol s\cdot\hat{\boldsymbol r})\right\rangle
 &=\frac14-\frac34x^2,\nonumber\\
 m_p\langle\Phi_{J_2}\rangle
 &=\frac{GM_\star m_pJ_{2,\star}R_\star^2}{a^3}
   \left(\frac14-\frac34x^2\right).
 \label{eq:app_Qaverage}
\end{align}
The term proportional to $1/4$ is independent of the directions and produces no orientation torque. Removing it leaves
\begin{equation}
 U_Q=-\frac{3GM_\star m_pJ_{2,\star}R_\star^2}{4a^3}x^2
     =-\frac{S\alpha}{2}x^2.
 \label{eq:UQ}
\end{equation}
Matching the coefficients and substituting equation~(\ref{eq:structure}) yields
\begin{equation}
 \alpha=\frac{3GM_\star m_pJ_{2,\star}R_\star^2}{2Sa^3}
 =\frac{3k_q}{2k_I}\frac{m_p}{M_\star}
   \left(\frac{R_\star}{a}\right)^3\Omega_\star.
 \label{eq:app_alpha}
\end{equation}
This recovers equation~(\ref{eq:alpha}); its units are those of $\Omega_\star$. The sign of the associated spin precession follows from the Poisson convention below.

\subsection{The Leading Relativistic Spin--Orbit Term}
We use constant-magnitude canonical spin variables and write the stellar spin angular momentum as $\boldsymbol S_\star\equiv S\boldsymbol s$. In the two-body center-of-mass frame, the leading spin--orbit Hamiltonian with only the stellar spin retained is
\begin{equation}
 H_{\rm SO}^{\rm LO}
 =\frac{G}{c^2r^3}\left(2+\frac{3m_p}{2M_\star}\right)
   \boldsymbol L_{\rm can}\cdot\boldsymbol S_\star.
 \label{eq:app_SOcanonical}
\end{equation}
This follows from equations~(3.3) and~(4.11a) of \citet{DamourJaranowskiSchafer2008}, with body 1 the star, body 2 the planet, and opposite canonical momenta in the center-of-mass frame. Here $r$ is their separation and $\boldsymbol L_{\rm can}$ is the canonical relative orbital angular momentum. At this order it may be replaced by the Newtonian $\boldsymbol L=\mu\boldsymbol r\times\dot{\boldsymbol r}$: post-Newtonian corrections to that replacement contribute beyond the retained spin--orbit order.

For the circular orbit, $\langle r^{-3}\rangle=a^{-3}$ and $L=\mu\sqrt{G(M_\star+m_p)a}$, with the reduced mass defined in equation~(\ref{eq:L}). Thus
\begin{equation}
 U_{\rm SO}=\langle H_{\rm SO}^{\rm LO}\rangle=S\nu x,\qquad
 \nu=\frac{GL}{c^2a^3}\left(2+\frac{3m_p}{2M_\star}\right).
 \label{eq:app_SOaverage}
\end{equation}
The positive coefficient agrees with the single-spin limit of equation~(2.4a) of \citet{Kidder1995}, after restoring $G/c^2$. This term is conventionally called 1.5PN under compact-object spin counting. We retain its leading orientation torque, without including higher-order spin--orbit terms or a complete post-Newtonian orbital Hamiltonian.

For any Hamiltonian $H$ that depends on the stellar-spin direction, the unit spin vector obeys the Poisson equation
\begin{equation}\dot{\boldsymbol s}=S^{-1}\nabla_{\boldsymbol s}H\times\boldsymbol s.\label{eq:app_unitPoisson}\end{equation}
\subsection{The Orbit-Precessing Frame}
Neglect orbital feedback and prescribe $\dot{\boldsymbol l}=g\boldsymbol k\times\boldsymbol l$ at fixed $\boldsymbol k$ and $I$. The inertial spin equation is
\begin{equation}
\begin{aligned}
 H_{\rm spin,in}&=-\frac{S\alpha}{2}x^2+S\nu x,\\
 \left(\frac{d\boldsymbol s}{dt}\right)_{\rm in}
 &=-\frac{1}{S}\boldsymbol s\times
   \frac{\partial H_{\rm spin,in}}{\partial\boldsymbol s}
  =(\alpha x-\nu)\boldsymbol s\times\boldsymbol l.
\end{aligned}
\label{eq:app_spin_in}
\end{equation}
The prescribed external forcing acts on the orbit normal and has no direct spin torque. In a frame rotating with angular velocity $g(t)\boldsymbol k$, $\boldsymbol l$ is fixed and the spin derivative becomes
\begin{equation}
 \left(\frac{d\boldsymbol s}{dt}\right)_{\rm rot}
 =\left(\frac{d\boldsymbol s}{dt}\right)_{\rm in}
  -g(t)\boldsymbol k\times\boldsymbol s.
 \label{eq:app_frame_derivative}
\end{equation}
Here $g$ is the signed nodal precession rate. Even when $g(t)$ varies, this transformation of the first-order direction equation has no additional $\dot g$ term. To obtain $-g\boldsymbol k\times\boldsymbol s$ from the spin Poisson equation~(\ref{eq:app_unitPoisson}), choose
\begin{equation}
\begin{aligned}
 H_{\rm frame}&=-Sg(t)\,\boldsymbol s\cdot\boldsymbol k,\\
 -\frac{1}{S}\boldsymbol s\times
   \frac{\partial H_{\rm frame}}{\partial\boldsymbol s}
 &=g\boldsymbol s\times\boldsymbol k
  =-g\boldsymbol k\times\boldsymbol s.
\end{aligned}
\label{eq:app_frame_term}
\end{equation}
The gradient is taken at fixed $t$ and $\boldsymbol k$. A function of time alone could be added to $H_{\rm frame}$ without changing the spin equation; we set it to zero. Adding this term to the inertial-frame spin Hamiltonian in equation~(\ref{eq:app_spin_in}) gives
\begin{equation}
 H_{\rm rot}^{(s)}=-\frac{S\alpha}{2}x^2+S\nu x
                   -Sg\,\boldsymbol s\cdot\boldsymbol k.
 \label{eq:app_rotH}
\end{equation}
The last term arises from the coordinate rotation in the reduced spin problem. Although the rotating-frame term depends on the external forcing through $g$, it must not be added to the inertial-frame Hamiltonian as another interaction energy.

Choose $\boldsymbol l$ as the polar axis, put $\boldsymbol k$ in the zero-azimuth meridian, and define $p=\cos\theta$; the phase angle $\phi$ has the right-handed orientation defined in the main text. Then
\begin{equation}
 \boldsymbol s\cdot\boldsymbol k
 =p\cos I+\sqrt{1-p^2}\sin I\cos\phi.
 \label{eq:app_geometry}
\end{equation}
Dividing equation~(\ref{eq:app_rotH}) by $S\alpha_{\rm ref}$ gives
\begin{equation}
 \widetilde{\mathcal H}
 =-\frac{f_\alpha}{2}p^2+\epsilon p
 -\zeta\left[p\cos I+\sqrt{1-p^2}\sin I\cos\phi\right].
 \label{eq:app_fixed_general}
\end{equation}
The physical canonical momentum conjugate to $\phi$ is $Sp$. With the above energy and time normalization, Hamilton's equations become $\phi'=\partial_p\widetilde{\mathcal H}$ and $p'=-\partial_\phi\widetilde{\mathcal H}$. Setting $f_\alpha=1$ recovers equation~(\ref{eq:fixedH}), with $B=\epsilon-\zeta\cos I$ and $C=-\zeta\sin I$. Section~\ref{sec:spindownfixed} instead prescribes $f_\alpha(u)$ in the same fixed-axis equations to compare trajectories with and without relativistic spin precession.

\section{Fixed-Axis Equilibria and Stability}\label{app:equilibria}
\subsection{Fixed-Axis Equilibria and Center--Saddle Bifurcations}\label{app:fixed_stability}
At fixed $f_\alpha$, $\epsilon$, $\zeta$, and $I$, a fixed-axis Cassini state is a stationary spin direction in the frame that precesses with the inner orbit. We first find these equilibria at fixed parameter values. Their continuation as a parameter changes describes an equilibrium branch, not the trajectory of a spin evolving through the sweep.

Using $u=\alpha_{\rm ref}t$, $p=\cos\theta$, and the phase angle $\phi$ defined in the main text, equation~(\ref{eq:app_fixed_general}) becomes
\begin{equation}
 \widetilde{\mathcal H}
 =-\frac{f_\alpha}{2}p^2+Bp+C\sqrt{1-p^2}\cos\phi,\qquad
 B=\epsilon-\zeta\cos I,\quad C=-\zeta\sin I.
 \label{eq:appB_H}
\end{equation}
Keeping $f_\alpha$ explicit initially allows the same equilibrium equations to apply to a selected time along the prescribed evolution of $f_\alpha(u)$. Hamilton's equations give
\begin{align}
 \phi'=\widetilde{\mathcal H}_p
 &=-f_\alpha p+B-\frac{Cp\cos\phi}{\sqrt{1-p^2}},\nonumber\\
 p'=-\widetilde{\mathcal H}_\phi
 &=C\sqrt{1-p^2}\sin\phi.
 \label{eq:appB_firstderivatives}
\end{align}
For $|p|<1$ and $C\ne0$, setting $p'=0$ requires $\phi=0$ or $\pi$ modulo $2\pi$. The three directions are then coplanar: the projections of $\boldsymbol s$ and $\boldsymbol k$ onto the inner orbital plane point in the same direction for $\phi=0$ and opposite directions for $\phi=\pi$. The other equilibrium condition, $\phi'=0$, fixes the obliquity on each branch.

To express that condition in terms of the true angle, use $0<\theta<\pi$ and
\[
 \widetilde{\mathcal H}_\theta=-\sin\theta\,\widetilde{\mathcal H}_p.
\]
Differentiating the angle form of equation~(\ref{eq:appB_H}) gives
\begin{equation}
 \widetilde{\mathcal H}_\theta
 =(f_\alpha\cos\theta-\epsilon)\sin\theta
 +\zeta\left(\cos I\sin\theta-\sin I\cos\theta\cos\phi\right).
 \label{eq:appB_theta_derivative}
\end{equation}
The combinations in parentheses are $\sin(\theta-I)$ at $\phi=0$ and $\sin(\theta+I)$ at $\phi=\pi$. The two dimensionless equilibrium equations are therefore
\begin{align}
 F_0(\theta)&=(f_\alpha\cos\theta-\epsilon)\sin\theta
                +\zeta\sin(\theta-I)=0,\qquad \phi=0,\nonumber\\
 F_\pi(\theta)&=(f_\alpha\cos\theta-\epsilon)\sin\theta
                +\zeta\sin(\theta+I)=0,\qquad \phi=\pi.
 \label{eq:appB_branches}
\end{align}
The first term is the combined classical and relativistic spin-precession contribution; the second arises from rotation of the orbit-precessing frame. Their balance gives a root, which, together with the corresponding value of $\phi$, specifies a Cassini equilibrium. At $p=\pm1$ the phase angle is undefined, and at $C=0$ the Hamiltonian is independent of it; these cases require the vector equations rather than division by the vanishing factors above.

To determine stability, perturb a stationary point by $(\delta p,\delta\phi)$, in that order. We take the perturbations to vary as $e^{\sigma u}$, so $\sigma$ is the characteristic exponent of the linearized system. Linearizing equation~(\ref{eq:appB_firstderivatives}) gives
\begin{equation}
 \begin{pmatrix}\delta p\\\delta\phi\end{pmatrix}'
 =
 \begin{pmatrix}
 -\widetilde{\mathcal H}_{p\phi}&-\widetilde{\mathcal H}_{\phi\phi}\\
 \widetilde{\mathcal H}_{pp}&\widetilde{\mathcal H}_{p\phi}
 \end{pmatrix}_{\rm eq}
 \begin{pmatrix}\delta p\\\delta\phi\end{pmatrix},
 \qquad
 \sigma^2=\widetilde{\mathcal H}_{p\phi}^{\,2}
          -\widetilde{\mathcal H}_{pp}\widetilde{\mathcal H}_{\phi\phi}.
 \label{eq:appB_linear}
\end{equation}
The derivatives entering this matrix are
\begin{align}
 &\widetilde{\mathcal H}_{pp}=-f_\alpha-\frac{C\cos\phi}{(1-p^2)^{3/2}},\nonumber\\
 &\widetilde{\mathcal H}_{\phi\phi}=-C\sqrt{1-p^2}\cos\phi,\qquad
 \widetilde{\mathcal H}_{p\phi}
 =\frac{Cp\sin\phi}{\sqrt{1-p^2}}.
 \label{eq:fixedHessian}
\end{align}
The mixed second partial derivative $\widetilde{\mathcal H}_{p\phi}$ vanishes on both coplanar branches. There, a positive product $\widetilde{\mathcal H}_{pp}\widetilde{\mathcal H}_{\phi\phi}$ gives imaginary eigenvalues and an elliptic center; a negative product gives real eigenvalues and a hyperbolic saddle. A center in this conservative problem is not an attracting state. When the product is zero, both eigenvalues vanish and the linear criterion no longer distinguishes the local phase portrait; we must also check whether the roots corresponding to Cassini equilibria coalesce and satisfy the nonzero-derivative conditions below.

Hold $f_\alpha$, $\epsilon$, and $I$ fixed and use $\zeta$ as the control parameter. Let $F(\theta;\zeta)=0$ denote the Cassini-equilibrium condition on the selected coplanar branch of equation~(\ref{eq:appB_branches}); the fixed parameters are suppressed. On the coplanar branches considered above, with $|p|<1$ and $C\ne0$, the phase-direction curvature $\widetilde{\mathcal H}_{\phi\phi}=-C\sqrt{1-p^2}\cos\phi\ne0$. Suppose the two roots corresponding to Cassini equilibria on this branch coalesce at $(\theta_{\rm SN},\zeta_{\rm SN})$, and define $\delta\theta=\theta-\theta_{\rm SN}$ and $\delta\zeta=\zeta-\zeta_{\rm SN}$. We consider only roots local to this point. To determine whether their coalescence is a nondegenerate center--saddle bifurcation along the chosen $\zeta$ path, we check
\begin{equation}
 F=0,\qquad F_\theta=0,\qquad
 F_{\theta\theta}\ne0,\qquad F_\zeta\ne0,
 \label{eq:appB_fold_conditions}
\end{equation}
with all derivatives evaluated at the root-coalescence point. The first two equalities locate the double root. The condition $F_{\theta\theta}\ne0$ tests whether the leading nonzero angular term is quadratic; if it vanishes, the square-root separation below no longer follows and higher-order terms must be examined. The condition $F_\zeta\ne0$ tests whether moving along the chosen $\zeta$ path unfolds the double root to first order; if it vanishes, the present one-parameter expansion cannot establish a nondegenerate center--saddle bifurcation. These conditions must be checked for the specific root-coalescence point; they are not additional physical assumptions.

Because $F=F_\theta=0$ at the center--saddle bifurcation, retaining the leading nonzero terms nearby gives
\[
 0\simeq F_\zeta\delta\zeta
     +\frac12F_{\theta\theta}(\delta\theta)^2,\qquad
 \delta\theta\simeq
 \pm\sqrt{-\frac{2F_\zeta\delta\zeta}{F_{\theta\theta}}}.
\]
Where the radicand is positive, two nearby real roots correspond to Cassini equilibria; this local pair is absent on the other side, although other equilibria may still exist.

To connect the double root to the linearized dynamics, use $p=\cos\theta$ and $\widetilde{\mathcal H}_p=0$ at equilibrium to obtain
\[
 F_\theta=\widetilde{\mathcal H}_{\theta\theta}
          =-\cos\theta\,\widetilde{\mathcal H}_p
           +\sin^2\theta\,\widetilde{\mathcal H}_{pp}
          =\sin^2\theta\,\widetilde{\mathcal H}_{pp}.
\]
For $\sin\theta\ne0$, $F_\theta=0$ is therefore equivalent to $\widetilde{\mathcal H}_{pp}=0$. At the two nearby roots, $F_\theta\simeq F_{\theta\theta}\delta\theta$ has opposite signs, so $\widetilde{\mathcal H}_{pp}=F_\theta/\sin^2\theta$ does as well. If $\widetilde{\mathcal H}_{\phi\phi}$ remains nonzero on the same coplanar branch, its sign is unchanged across this small neighborhood. The mixed second partial derivative vanishes there, and equation~(\ref{eq:appB_linear}) gives $\sigma^2=-\widetilde{\mathcal H}_{pp}\widetilde{\mathcal H}_{\phi\phi}$: the signs of $\sigma^2$ at the two roots are opposite, so one is an elliptic center and the other a hyperbolic saddle. When the roots meet, $F_\theta=\widetilde{\mathcal H}_{pp}=0$ and the linearized eigenvalues vanish. This alone does not establish a nondegenerate center--saddle bifurcation; the two nonzero derivatives in equation~(\ref{eq:appB_fold_conditions}) must also be checked. This describes equilibria at fixed parameters, not an actual trajectory entering the resonance island.

Set $f_\alpha=1$ for the critical curve used in the main text. From $\widetilde{\mathcal H}_{pp}=0$ on a coplanar branch,
$C\cos\phi=-(1-p^2)^{3/2}$. Substitution into $\widetilde{\mathcal H}_p=0$ gives
\begin{equation}
 0=-p+B+p(1-p^2)=B-p^3,\qquad
 B=p^3,\quad |C|=(1-p^2)^{3/2}.
 \label{eq:appB_fold_parametric}
\end{equation}
Taking the $2/3$ powers eliminates $p$:
\begin{equation}
 |B|^{2/3}+|C|^{2/3}=p^2+(1-p^2)=1.
 \label{eq:appB_astroid}
\end{equation}
Nondegenerate center--saddle bifurcations lie on the smooth parts of this curve and must also satisfy equation~(\ref{eq:appB_fold_conditions}) for the chosen parameter path. Its cusps $(B,C)=(\pm1,0)$ and $(0,\pm1)$ are exceptional: the former involve the polar, zero-coupling limit, whereas the latter have $p=0$ and a vanishing cubic derivative of the Hamiltonian. They cannot be treated as nondegenerate center--saddle bifurcations.

For the retrograde nodal-precession case considered here, with $\zeta_{\rm SN}<0$, take $f_\alpha=1$, $\epsilon=0$, $\phi=\pi$, and $0<I<\pi/2$, with the coalescing root in $0<\theta<\pi/2$. Then
\begin{align}
 &F_\pi=\sin\theta\cos\theta+\zeta\sin(\theta+I)=0,\nonumber\\
 &F_{\pi,\theta}=\cos(2\theta)+\zeta\cos(\theta+I)=0.
 \label{eq:appB_classical_pair}
\end{align}
Multiplying the second equation by $\sin(\theta+I)$ and subtracting the first times $\cos(\theta+I)$ eliminates $\zeta$:
\begin{align}
 0&=\cos(2\theta)\sin(\theta+I)
       -\sin\theta\cos\theta\cos(\theta+I)\nonumber\\
  &=\cos^3\theta\sin I-\sin^3\theta\cos I.
 \label{eq:appB_classical_eliminate}
\end{align}
Hence $\tan^3\theta_{\rm SN,0}=\tan I$. Inserting this relation into the first equation of~(\ref{eq:appB_classical_pair}) yields
\begin{align}
 \zeta_{\rm SN,0} 
 &=-\frac{\sin\theta_{\rm SN,0}\cos\theta_{\rm SN,0}}
         {\sin(\theta_{\rm SN,0}+I)}
 \nonumber\\
 &=-\frac{1}{\cos I(1+\tan^2\theta_{\rm SN,0})^{3/2}}
 =-\left[(\cos I)^{2/3}+(\sin I)^{2/3}\right]^{-3/2}.
 \label{eq:appB_classical_threshold}
\end{align}
These steps recover equation~(\ref{eq:classicalfold}) for the stated critical solution.

Now retain $\epsilon$ and continue the same coalescence locus while the nondegenerate center--saddle bifurcation conditions above remain satisfied at fixed $I$ and $f_\alpha=1$. Differentiating $F_\pi(\theta_{\rm SN},\zeta_{\rm SN},\epsilon)=0$ gives
\begin{align}
 0&=F_{\pi,\theta}\frac{d\theta_{\rm SN}}{d\epsilon}
   +F_{\pi,\zeta}\frac{d\zeta_{\rm SN}}{d\epsilon}
   +F_{\pi,\epsilon}\nonumber\\
 &=\sin(\theta_{\rm SN}+I)\frac{d\zeta_{\rm SN}}{d\epsilon}
   -\sin\theta_{\rm SN}.
 \label{eq:appB_fold_differential}
\end{align}
The term containing $d\theta_{\rm SN}/d\epsilon$ vanishes because the point remains on the center--saddle bifurcation. Provided $\sin(\theta_{\rm SN}+I)\ne0$,
\begin{align}
 &\frac{d\zeta_{\rm SN}}{d\epsilon}=\frac{\sin\theta_{\rm SN}}{\sin(\theta_{\rm SN}+I)},\nonumber\\
 &\zeta_{\rm SN}(\epsilon)=\zeta_{\rm SN,0}
  +\epsilon\frac{\sin\theta_{\rm SN,0}}{\sin(\theta_{\rm SN,0}+I)}
  +O(\epsilon^2).
 \label{eq:appB_fold_expansion}
\end{align}
At $I=20^\circ$, the classical slope is $0.70486$. With $\epsilon=0.048079$, the first-order shift is $0.03389$, whereas direct solution of the two root-coalescence conditions gives the reported thresholds $-0.57365$ and $-0.53993$, and shift $0.03372$. The latter is a numerical root result, not the first-order approximation. Center and saddle locations characterize the fixed-parameter phase space; establishing capture still requires a trajectory to enter the separatrix-bounded island and satisfy the retention criterion.

\section{Controlled Coefficient Paths and Long-Term Outcome Checks}\label{app:pathchecks}

\subsection{Matched-endpoint weakening paths in Figure~\ref{fig:decliningtargetsummary}}
The calculations in Figure~\ref{fig:decliningtargetsummary}(b),(c) separate endpoint effects from path effects. All three histories start at $(f_\alpha,\zeta)=(1,-0.95)$ and reach $(0.5,-0.25)$ within a total duration $u_r$, while differing only in the order of the two coefficient changes. They are prescribed inputs for a controlled dynamical comparison rather than histories derived from a specific disk-evolution model.

Let $q=u/u_r$ and $h(x)=3x^2-2x^3$. The endpoint-normalized exponential interpolation from $\zeta_a$ to $\zeta_b$ is
\begin{equation}
 \zeta_{\rm exp}(t;\zeta_a,\zeta_b,\Delta u)=
 \zeta_b+(\zeta_a-\zeta_b)
 \frac{\exp(-13t/\Delta u)-\exp(-13)}{1-\exp(-13)},
 \qquad 0\leq t\leq\Delta u .
 \label{eq:app_declining_exp}
\end{equation}
The $f_\alpha$-first path uses $f_\alpha=1-0.5h(2q)$ and $\zeta=-0.95$ in the first half, followed by fixed $f_\alpha=0.5$ and $\zeta=\zeta_{\rm exp}(u-u_r/2;-0.95,-0.25,u_r/2)$. The $|\zeta|$-first path reverses these stages. The joint path uses $f_\alpha=1-0.5h(q)$ and $\zeta=\zeta_{\rm exp}(u;-0.95,-0.25,u_r)$ throughout the ramp. Both coefficients remain fixed after $u=u_r$.

The sequential histories pass through an intermediate state in which one coefficient has changed while the other remains near its initial value; the joint history avoids this state. Their equilibria and separatrices can therefore move differently despite common endpoints. At $u_r=520$, PN-on gives a lower terminal target-libration fraction along all three paths, but by different amounts. Along the $|\zeta|$-first path, the results for $u_r=260,520,1040$ do not follow one monotonic ordering. Phase-grid refinement preserves these directions. Different ramp durations also leave different constant-coefficient diagnostic intervals before the common endpoint $u=2520$. The calculations therefore support path and duration sensitivity without establishing a general rate law.

\subsection{Sign reversal for a second pair of matched endpoints}
To test whether the lower PN-on fractions in Figure~\ref{fig:decliningtargetsummary} are path independent, we prescribe a second change from $(f_\alpha,\zeta)=(1,-0.03)$ to $(0.5,-0.20)$. With $I=20^\circ$, $\theta_0=45^\circ$, the same uniform initial phases, and $q=u/u_r$, the paths for $0\le q\le1$ are
\begin{equation}
\begin{aligned}
(f_\alpha,\zeta)_{f_\alpha\text{-first}}&=
\begin{cases}(1-0.5h(2q),-0.03),&q\le1/2,\\(0.5,-0.03-0.17h(2q-1)),&q>1/2,
\end{cases}\\
(f_\alpha,\zeta)_{|\zeta|\text{-first}}&=
\begin{cases}(1,-0.03-0.17h(2q)),&q\le1/2,\\(1-0.5h(2q-1),-0.20),&q>1/2,
\end{cases}\\
(f_\alpha,\zeta)_{\rm joint}&=(1-0.5h(q),-0.03-0.17h(q)).
\end{aligned}
\label{eq:app_matched_paths}
\end{equation}
The coefficients remain at their common endpoints after $u=u_r$, followed by another $2400$ time units of integration. At $u_r=800$, the PN-off/on target-libration counts are $110/128$ and $81/128$ for the $f_\alpha$-first path, $102/128$ and $82/128$ for the $|\zeta|$-first path, and $77/128$ and $91/128$ for the joint path. The two sequential paths therefore give negative PN differences, whereas the joint path gives a positive difference. Increasing the phase grid to $256$ while halving the output interval and maximum step preserves all three signs; the largest change in a terminal fraction is $1.56$ percentage points. Every trajectory is classified as target-center libration or circulation, with no unresolved or coordinate-pole cases. The path can therefore change the sign for this endpoint pair, but the result remains conditional on the prescribed endpoints, phase measure, and durations.

\subsection{Long-term outcomes for strengthening external precession}
This check asks whether short-term retention later becomes escape, recapture, or libration about another Cassini center. Every phase starts outside the target island and enters at least once in both PN calculations. After the coefficients stop changing, the trajectories are continued through $u=7000$. The extension finds no libration about another center, recapture, or unresolved trajectory, and short-term continuous retention agrees phase by phase with long-term target libration. Continuous retention, total final capture, and terminal target libration therefore have identical counts only for these verified ensembles; the identity does not automatically extend to other parameter points. Table~\ref{tab:app_strengthening_final} gives the mutually exclusive terminal classes.
\begin{table}[h!]
\centering\small
\caption{Long-term terminal classes while the magnitude of external nodal precession strengthens. Every librator is associated with the target $\phi=0$ Cassini center.}
\label{tab:app_strengthening_final}
\begin{tabular}{rr rr rr}
\hline\hline
$u_r$ & $N$ & \multicolumn{2}{c}{PN-off} & \multicolumn{2}{c}{PN-on}\\
 & & libration & circulation & libration & circulation\\
\hline
200  & 512  & 370 & 142 & 304 & 208\\
400  & 512  & 390 & 122 & 446 & 66\\
400  & 1024 & 777 & 247 & 893 & 131\\
600  & 512  & 376 & 136 & 359 & 153\\
800  & 512  & 394 & 118 & 348 & 164\\
1000 & 512  & 394 & 118 & 416 & 96\\
\hline\hline
\end{tabular}
\end{table}

\section{Final-State Classification and Numerical Checks}\label{app:numerics}\label{app:extendedscans}\label{app:retention400checks}
The representative trajectory in Figure~\ref{fig:capturefixed} uses $I=20^\circ$, $\theta_0=45^\circ$, $\phi_0=\pi/8$, $f_\alpha=1$, and $u_r=600$. The target-island canonical area grows from $1.6176$ to $5.2296$ in PN-off and from $1.6155$ to $5.1628$ in PN-on. The PN-on trajectory enters at $u\simeq427.251$ and remains inside, whereas the PN-off trajectory enters at $u\simeq474.151$ and departs at $u\simeq504.415$. When the ramp ends, their energy gaps relative to the instantaneous saddle are $9.7676\times10^{-3}$ and $-2.1996\times10^{-3}$, respectively. Fixed-endpoint energy contours and extended integrations give the same retained and circulating outcomes. These values support the mechanism discussed in the main text; the single exploratory phase is not used as an ensemble statistic. The five ramp durations and long-term counts used in Figure~\ref{fig:captureprob} are listed in Table~\ref{tab:app_strengthening_final}.

For parameter combinations in Section~\ref{sec:commonhistorymap} without a final saddle, we use the frame co-precessing with the inner orbit: $\hat{\boldsymbol z}=\boldsymbol l$, $\hat{\boldsymbol x}=[\boldsymbol k-(\boldsymbol k\cdot\boldsymbol l)\boldsymbol l]/\sin I$, and $\hat{\boldsymbol y}=\hat{\boldsymbol z}\times\hat{\boldsymbol x}$. At the parameter values reached when the prescribed change ends, we solve Equation~(\ref{eq:appB_branches}) and retain only elliptic roots with $\widetilde{\mathcal H}_{pp}\widetilde{\mathcal H}_{\phi\phi}>0$. For equilibrium obliquity $\theta_{\rm eq}$, the unit directions on the $\phi=0$ and $\phi=\pi$ branches are $(\sin\theta_{\rm eq},0,\cos\theta_{\rm eq})$ and $(-\sin\theta_{\rm eq},0,\cos\theta_{\rm eq})$, respectively. Each sampled parameter combination has one target elliptic center on the $\phi=0$ branch. Denote its direction by $\boldsymbol c_0$ and the directions of other elliptic centers by $\mathcal C_{\rm other}$. For uniformly sampled times $u_k\ge520$, we compute
\[
 \overline{\boldsymbol s}=\frac{1}{N_t}\sum_{k=1}^{N_t}\boldsymbol s(u_k),\qquad
 D=\overline{\boldsymbol s}\cdot\boldsymbol c_0-
   \max_{\boldsymbol c\in\mathcal C_{\rm other}}
       (\overline{\boldsymbol s}\cdot\boldsymbol c).
\]
Here $N_t$ counts samples after the coefficients stop changing, spaced by $0.5$ time units; the mean vector is not renormalized. A trajectory approaching the phase-coordinate pole ($\min\sqrt{s_x^2+s_y^2}<10^{-4}$) remains unclassified by phase. Otherwise, at least three net windings identify circulation, while fewer than three net windings and at least six phase turning points qualify a trajectory for identifying its libration center. For trajectories meeting that libration criterion when no final saddle exists, $D\ge0.05$ assigns libration about the target center, $D\le-0.05$ assigns libration about another center, and intermediate cases remain unresolved; when a final saddle exists, assignment instead uses the energy difference from that saddle. The dimensionless $0.05$ is a prescribed classification margin, not a physical threshold; the checks reported here do not establish insensitivity to this margin.

Counts use saved phase ensembles. At $u_r=400$, refinement from $512$ to $1024$ fixed-axis phases changes retained counts from $(390,446)$ to $(777,893)$; common phases agree. Over nine neighboring durations, each retained fraction changes by at most $0.00293$, without changing the signs of PN-on minus PN-off. Two brief entries missed by coarser sampling are not retained. Independent vector integrations differ from ensemble states by less than $3.1\times10^{-9}$; integrating the saddle-energy-gap rate reproduces direct changes within $1.5\times10^{-8}$. These sensitivity tests are not random-sample confidence intervals.

For decreasing classical spin precession, tightened tolerances and extension through $u=7000$ preserve all entry, retention, and final-motion assignments. The weakening-nodal experiment is extended to $u=2520$, providing at least $20$ return intervals per trajectory without changing final classifications. The selected transfer trajectory's independently located crossing differs by less than $10^{-9}$. The provenance guide identifies all original inputs, outputs, and verification scripts.

For the sole negative cell, $(I,\epsilon)=(10^\circ,0.02)$, in Figure~\ref{fig:decliningtargetsummary}(a), the PN-off/on target-libration counts at $N=128,256,512,1024$ are $(94,93)$, $(187,186)$, $(375,372)$, and $(750,743)$, respectively; the corresponding PN-on minus PN-off fraction differences are $-1/128$, $-1/256$, $-3/512$, and $-7/1024$. The difference remains negative and below one percentage point. One trajectory in the $N=1024$ PN-on ensemble approaches the phase-coordinate pole and is not classified by phase; assigning it to target libration would not change the sign. Across these refinements, the unit-vector norm error is at most $9.1\times10^{-14}$ and the Hamiltonian variation after the coefficients become constant is at most $1.2\times10^{-13}$. This test supports the sign at this cell but does not turn its small magnitude into a general relativistic suppression result.

For the recapture example in the main text, we keep $N=256$, reduce the output interval from $0.5$ to $0.25$, and successively reduce the maximum step from $0.125$ to $0.0625$ and $0.03125$. All three integrations give the same two-entry, one-exit sequence and classify the selected trajectory as terminal target-center libration; the largest change in the exit time is $0.25$ time units. Doubling the phase grid to $N=512$ preserves the directed-crossing counts for matched phases. At the same time, $19/256$ PN-on trajectories at $(I,\epsilon)=(50^\circ,0.02)$ change terminal class when the output interval is reduced, so the corresponding heatmap cell is masked. This test distinguishes convergence of the recrossing event from nonconvergence of the ensemble terminal fraction.

\bibliographystyle{aasjournalv7.1}
\bibliography{references}
\end{document}